\documentclass[lettersize,journal]{IEEEtran}
\IEEEoverridecommandlockouts
\usepackage{float}
\usepackage{placeins}
\usepackage{stfloats}
\usepackage{setspace}
\usepackage{graphicx}
\usepackage[protrusion=false,expansion=false]{microtype}

\usepackage[caption=false,font=normalsize,labelfont=sf,textfont=sf]{subfig}

\usepackage{cite}
\usepackage{lipsum}
\usepackage{cuted}
\usepackage{amsmath,amssymb,amsfonts}\allowdisplaybreaks
\usepackage{mathrsfs}
\usepackage{amsthm}
\usepackage{algorithm}
\usepackage{algorithmic}

\graphicspath{{./figures/}}
\usepackage{textcomp}
\usepackage{xcolor}

\usepackage{etoolbox}
\makeatletter
\patchcmd{\float@makebox}{\hsize}{\begingroup\color{.}\hsize}{}{}
\patchcmd{\float@makebox}{\vskip\z@}{\vskip\z@\endgroup}{}{}
\makeatother

\usepackage{verbatim}
\usepackage{dsfont}
\usepackage{soul}
\usepackage{enumerate}
\usepackage{diagbox}
\usepackage{bm}
\usepackage{multicol}
\usepackage{booktabs}
\usepackage{tabularx}

\newcommand{\cA}{\mathcal{A}}\newcommand{\cD}{\mathcal{D}}

\newcommand{\cM}{\mathcal{M}}\newcommand{\cN}{\mathcal{N}}\newcommand{\cO}{\mathcal{O}}\newcommand{\cP}{\mathcal{P}}

\newcommand{\cU}{\mathcal{U}}

\newtheorem{myth}{Theorem}

\newtheorem{myprop}[myth]{\bf Proposition}

\newtheorem{myle}[myth]{\bf Lemma}

\AtBeginDocument{\typeout{PAGECHECK paperwidth=\the\paperwidth; paperheight=\the\paperheight; textwidth=\the\textwidth; textheight=\the\textheight; columnsep=\the\columnsep}}

\AtBeginDocument{%
  \setlength{\jot}{1pt}%
  \setlength{\abovedisplayskip}{2.3pt plus 1pt minus 1pt}%
  \setlength{\belowdisplayskip}{2.3pt plus 1pt minus 1pt}%
  \setlength{\belowdisplayshortskip}{2.3pt plus 1pt minus 1pt}%
}
\begin{document}
\bstctlcite{IEEEauthorcontrol}

\title{\fontsize{24}{28}\selectfont QoS-Constrained Power Minimization for NOMA-Assisted Multi-Waveguide PASS}
\author{Yue~Zhang,~\IEEEmembership{Member,~IEEE},~and~Yaru~Fu,~\IEEEmembership{Senior Member,~IEEE}%
\thanks{Yue Zhang is with the Department of Electronic Engineering, Shantou University, Shantou 515063, China (e-mail: yuezhang@stu.edu.cn).}%
\thanks{Yaru Fu is with the School of Science and Technology, Hong Kong Metropolitan University, Hong Kong, China (e-mail: yfu@hkmu.edu.hk).}%
\thanks{This work has been submitted to the IEEE for possible publication. Copyright may be transferred without notice, after which this version may no longer be accessible.}}

\markboth{}
{Zhang and Fu: Power-Efficient NOMA-Assisted PASS}
\maketitle

\begin{abstract}
This paper studies the joint design of antenna activation, user association, and power allocation in QoS-aware NOMA-assisted pinching-antenna systems (PASS) with multiple waveguides.
The objective is to minimize the total transmit power while satisfying individual users' rate requirements, addressing a classical optimization problem in 6G networks.
Thereof, antenna activation changes both the desired and interfering channels, thereby tightly coupling the three optimization variables.
To address this problem, we first analyze the single-waveguide case to establish the properties needed for multi-waveguide optimization.
For a single user, we establish a projection-threshold structure for the optimal active set, yielding a globally optimal, polynomial-time algorithm for joint power allocation and antenna activation decisions. 
For multiple users, we derive the optimal user powers in closed form for any given active set. This result enables joint activation and power optimization through a branch-and-bound (B\&B) search with two analytical power lower bounds.
We also develop a local search method to reduce computational cost and initialize B\&B.
For multiple waveguides, we develop an iterative power allocation method to minimize transmit power, accounting for inter-waveguide interference.
We also extend the single-waveguide activation methods and jointly optimize user association with user transfers and exchanges.
Simulation results validate our theoretical analysis and demonstrate substantial performance gains over various benchmark schemes.
\end{abstract}

\section{Introduction}
\label{sec1}

In recent years, pinching-antenna systems (PASS) have attracted considerable attention owing to their ability to control radiation pattern \cite{Ding2025Flexible,Liu2026A} and to generate line-of-sight (LoS) links. Each pinching antenna (PA) along the dielectric waveguide taps the guided electromagnetic field and re-radiates it into free space, with its position determining the propagation distance, line-of-sight (LoS) conditions, and the received signal phase. As a result, optimizing radiation locations is critical for effective signal combining and interference management. The authors in \cite{Liu2026Architecture} reviewed the transmission architectures enabled by this flexibility, while \cite{Qian2026Pinching} analyzed centralized and distributed PA deployments to compare their spectral efficiency. Additionally, PASS has been investigated in the context of integrated sensing and communication (ISAC), i.e., \cite{Qin2026ISAC} discussed the opportunities and design challenges for 6G ISAC, and \cite{Qin2025ISAC} studied joint antenna positioning and power allocation under sensing and energy constraints. 


Building on these advances, a growing body of work focuses on optimizing PA positions jointly with transmission resources. Many existing designs, however, assume that the PA positions are continuously adjustable \cite{Xu2026Joint,Chen2026Hybrid}, whereas real-time repositioning in practice is fundamentally constrained by the speed and precision of the underlying positioning mechanism.
A more practical alternative is to deploy PAs at predetermined positions and adapt transmission by selecting which antennas to activate \cite{NOMA_PA_ding,Wang2025Activation}, while electronically tunable modules offer another means of controlling radiation \cite{Plataorozco2026Modular}. 
Moreover, non-orthogonal multiple access (NOMA) has been shown to improve PASS performance over orthogonal multiple access (OMA) \cite{Wang2025Activation,Huang2026Power}. 
This gain requires power allocation and successive interference cancellation (SIC) to be coordinated with antenna activation. 
Furthermore, the use of multiple waveguides provides additional spatial degrees of freedom but also greatly complicates system design, as user association and inter-waveguide interference must be considered. 
In this work, we jointly optimize antenna activation, user association, and power allocation to minimize transmit power subject to individual quality-of-service (QoS) constraints in a multi-waveguide PASS. 
We review the related work from the following three aspects.
\subsection{Single-Waveguide PASS}
Single-waveguide studies establish how radiation geometry
affects achievable rates.
In \cite{Ouyang2026Capacity,Hou2026On}, the authors analyzed the achievable uplink capacity to show the benefits of reconfigurable PA locations.  
For single-user downlink transmission, a two-stage placement method was proposed in \cite{Xu2025Rate} to reduce path loss and then adjust positions for constructive combining.
This separation shows why choosing the nearest locations alone can be insufficient. 
Analytical placement solutions were further obtained in \cite{Ding2026Analytical} for different multiple-access and fairness objectives. 
Furthermore, the authors in \cite{Xu2026Pinching} incorporated in-waveguide attenuation and showed how it changes the optimal antenna position. 

Besides antenna placement, power allocation is also important for NOMA-assisted PASS. In \cite{Xu2025Qos}, the authors considered two downlink users and maximized one user's rate subject to the other's QoS requirement. They used block coordinate descent and successive convex approximation (SCA) for the multi-PA case. In \cite{Zhou2025SumRate}, closed-form power allocation was combined with antenna position optimization to maximize the sum rate of NOMA users. The authors in \cite{Cheng2026On} compared the performance of OMA and NOMA, while multicast transmission was investigated in \cite{Shan2026Exploiting}. For power minimization, the comparison in \cite{Ren2026NomaOma} showed that the preferred access scheme depends on the rate requirements and whether PA positions can change between time slots. The flexible hybrid NOMA design in \cite{Huang2026Power} used this freedom to reduce transmit power.
The above studies demonstrate the benefits of optimizing PA positions or active sets. However, they do not provide an exact characterization of the power-minimizing active set. We first analyze this problem in the single-user case and then develop antenna activation strategies for the multi-user setting. 
\subsection{Multi-Waveguide PASS}
Multiple waveguides provide additional spatial degrees of freedom but also introduce two key design challenges: how to exploit their spatial transmission capabilities and how to allocate them among users.
To address the first question, joint digital beamforming and PA placement were studied in \cite{Bereyhi2026Mimo,Xu2026Joint}. 
The second question concerns the multiple-access schemes.
The authors in \cite{Zhao2026Pinching} investigated waveguide multiplexing, division, and switching, which offer distinct mechanisms for exploiting the available waveguides. 
One such approach assigns a dedicated waveguide to each user through waveguide division multiple access \cite{Zhao2026Waveguide}. 
Beyond waveguide allocation alone, the design in \cite{Ren2026Multiple} also allocates frequency resources to improve user fairness.
Since NOMA can further enable power-domain user multiplexing, NOMA-assisted PASS was studied in \cite{Gan2026NomaBeamforming}, where beamforming, antenna placement, and power allocation were jointly optimized using gradient-based and particle swarm methods.

Beyond transmission design, user scheduling and association also greatly impact the performance of multi-waveguide PASS.
For user selection, the hierarchical framework in \cite{Li2026Rate} jointly optimized user scheduling, PA placement, and power allocation, while \cite{Qian2026User} used geometry and channel orthogonality to select users in overloaded PASS.
Moreover, cell-free deployment and transmission were investigated in \cite{Li2026Pinching}, while \cite{Jiang2026Pinching} proposed a two-stage access point-user association and pinching beamforming scheme. 
Interference coordination is another concern when multiple cells operate together, as addressed by the multicell beamforming design in \cite{Chen2026Pinching}.
With predetermined PA positions, the joint design problem instead reduces to selecting the active antennas together with the corresponding user associations. For this setting, Wang et al. \cite{Wang2025Activation} employed a coalitional game framework to jointly optimize antenna activation and user association in NOMA-assisted PASS, followed by power allocation for sum-rate maximization using either polyblock outer approximation (POAA) or SCA.

For power minimization, \cite{Xu2026DiscretePower} jointly optimized discrete activation and digital beamforming using branch-and-bound (B\&B) under signal-to-interference-plus-noise ratio (SINR) constraints. Its bounds rely on convex relaxations that treat other users' signals as interference. The results cannot be directly applied to our waveguide-specific NOMA groups, whose decoding constraints involve SIC. 
In this paper, we exploit the structure of NOMA power allocation to derive suitable activation bounds and then extend the resulting methods to joint optimization of antenna activation and user association.
\subsection{QoS-Constrained Power Optimization}
Power minimization under QoS constraints has been extensively
studied in conventional wireless networks.
The distributed algorithm in \cite{Foschini1993DistributedPower} updates each transmitter's power based on its observed interference and target SINR.
Yates \cite{yate} established a standard-interference-function framework and proved convergence to the least feasible power vector under appropriate conditions.
In NOMA, the required power also depends on the SIC order, which can vary when transmit powers in other cells change.
Our prior work in \cite{Fu2017Distributed} addressed this coupling between power allocation and decoding orders in multicell NOMA. We subsequently studied power control for multi-waveguide NOMA-assisted PASS in \cite{fu2025power}, where inter-waveguide interference couples their power requirements.

In PASS, power minimization also depends on the chosen performance criterion and channel assumptions. In \cite{Zhou2026Spectral} and \cite{Zhu2026Se}, the authors investigated spectral-energy efficiency tradeoffs, while in \cite{Zeng2026Robust}, the authors studied outage-constrained allocation under location uncertainty. These works consider performance criteria and robustness constraints that differ from power minimization under predetermined rate requirements and perfectly known channels. 
For our setting, interference-based power control provides a useful starting point once activation and association are fixed. It does not directly solve the joint problem, since PA activation changes the desired and interfering channels, while user association changes the SIC groups. Power allocation must therefore be coupled with these discrete decisions.
\subsection{Research Gap and Contributions}
The above studies have addressed NOMA activation for
sum-rate maximization \cite{NOMA_PA_ding,Wang2025Activation}, discrete activation with digital beamforming for power minimization \cite{Xu2026DiscretePower}, and interference-coupled NOMA power control \cite{Fu2017Distributed,fu2025power}. 
However, none of these studies addresses total transmit power minimization through joint PA activation, user association, and power allocation in multi-waveguide NOMA-assisted PASS under given individual data rate requirements.
We address this problem by first establishing single-waveguide results and then extending them to joint optimization across multiple waveguides. Our main contributions are as follows.
\begin{itemize}
\item For the single-waveguide case, by exploiting the recursive structure of NOMA interference, we derive the optimal NOMA power allocation in closed form for an arbitrary set of active PAs and any number of users. 
In the special case of a single user, we further establish a necessary and sufficient condition for an additional PA to reduce power and prove a projection threshold property of the optimal set.
This property leads to a globally optimal activation algorithm with complexity $\cO(M^3\log M)$, where $M$ is the number of candidate PAs.
\item For the single-waveguide multi-user case, using the closed-form optimal power allocation derived above, we establish two analytical lower bounds for an exact B\&B search for optimal PA activation. We also develop a greedy local search (GLS) method as a low-complexity alternative and initializer. Simulations demonstrate substantial power savings over the benchmark activation schemes under the same user rate requirements.
\item For multiple waveguides, we characterize the
feasibility of power allocation for a given activation and association and derive an iterative method that converges to the minimum required power.
Building on single-waveguide activation methods, we develop a joint algorithm that alternates PA activation with user transfers and exchanges. 
Compared to the CG+POAA benchmark, the B\&B-based joint scheme achieves power savings of $83.7\%$-$88.0\%$ while satisfying its user-specific rates.
\end{itemize}


\textit{Notation:} Bold letters denote vectors or matrices. Calligraphic letters denote sets or optimization problems. For a vector $\bm{x}$, $\|\bm{x}\|_1=\sum_i|x_i|$, and $\|\bm{x}\|$ denotes its Euclidean norm. $\|\mathbf{A}\|_\infty$ is the maximum absolute row sum. For a complex scalar $z$, $z^*$, $\mathrm{Re}\{z\}$, $|z|$, and $\arg z$ denote its conjugate, real part, magnitude, and phase, respectively. $|\mathcal{S}|$ denotes set cardinality. $\operatorname{diag}(\bm{x})$ forms a diagonal matrix from $\bm{x}$. $\rho(\mathbf{A})$ and $\mathbb{E}[\cdot]$ denote spectral radius and expectation, respectively. The operation $a\bmod b$ returns the remainder in $[0,b)$ for $b>0$. The imaginary unit is $j=\sqrt{-1}$.
\begin{figure}[t]
    \centering
    \includegraphics[width=0.84\linewidth]{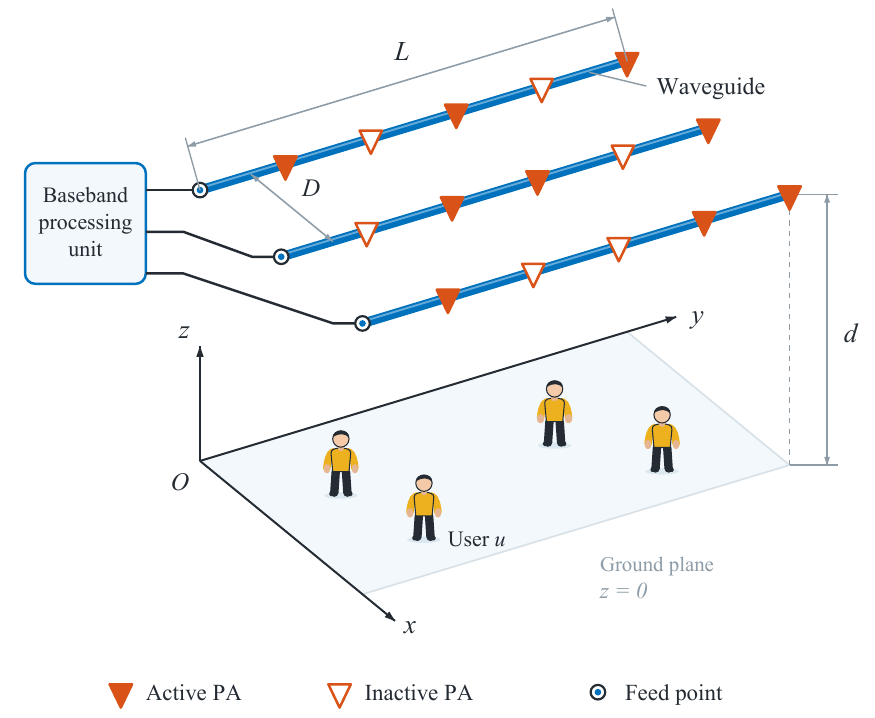}
    \caption{System model of the NOMA-assisted PASS with multiple waveguides.}
    \label{fig1}
\end{figure}
\section{System Model and Problem Formulation}
As shown in Fig. \ref{fig1}, we consider a PASS consisting of $N$ waveguides, $M$ candidate PAs per waveguide, and $U$ users. The waveguide and user index sets are $\cN=\{1,\ldots,N\}$ and $\cU=\{1,\ldots,U\}$, respectively. The binary indicator $\phi_{n,u}=1$ when user $u$ is associated with waveguide $n$ and equals zero otherwise. Each user has one serving waveguide, and each waveguide serves at most $\bar U$ users, as constrained by
\begin{align}
\sum_{n\in\cN}\phi_{n,u}=1,\quad u\in\cU,\label{con_user}\\
\sum_{u\in\cU}\phi_{n,u}\le\bar U,\quad n\in\cN.\label{con_antennas}
\end{align}
Let $\cM_n=\{1,\ldots,M\}$ index the candidate PAs on waveguide $n$, and let $\xi_{n,m}=1$ if PA $m$ on waveguide $n$ is activated and equals zero otherwise.  We assume that a serving waveguide activates at least one PA.

Let $\tilde{\bm\psi}_u=(\tilde x_u,\tilde y_u,0)$, $\bm\psi_{n,0}=(x_{n,0},y_{n,0},d)$, and $\bm\psi_{n,m}=(x_{n,m},y_{n,m},d)$ denote the positions of the user, feed point, and PA, respectively. The waveguides are parallel to the $y$-axis, with height $d$, length $L$, and spacing $D$. We use $x_{n,m}=D(n-1)$ for $m=0,\ldots,M$, and equally spaced candidates $y_{n,m}=Lm/M$. The free space and guided wavelengths satisfy $\lambda_g=\lambda/n_{\mathrm{eff}}$, where $n_{\mathrm{eff}}>1$ is the effective refractive index \cite{PozarMicro}.

The channel gain between the $m$-th antenna on waveguide $n$ and user $u$ can be depicted by \cite{Ding2025Flexible,Zhang2022Beam}
\begin{align}
    h_{n,m,u}=\frac{\sqrt{\eta}e^{-j\left(\frac{2\pi}{\lambda}\lVert \tilde {\boldsymbol \psi}_{u}- {\boldsymbol \psi}_{n,m} \rVert + \frac{2\pi}{\lambda_g}\lVert{\boldsymbol \psi}_{n,0}-{\boldsymbol \psi}_{n,m}\rVert\right)}}{\lVert\tilde {\boldsymbol \psi}_{u}- {\boldsymbol \psi}_{n,m}\rVert},
    \label{channel_gain}
\end{align}
where $\eta=c^2/(16\pi^2f_\mathrm{c}^2)$, and $c$ and $f_\mathrm{c}$ denote the speed of light and carrier frequency, respectively.

NOMA multiplexes the users in $\cU_n$ on the same waveguide. Let $s_u$ denote the transmit signal of user $u$ and satisfy $\mathbb E[|s_u|^2]=1$, and let $P_n$ and $\alpha_{n,u}$ denote the transmit power of waveguide $n$ and user power fraction on that waveguide, respectively. For a serving waveguide $n$, we have $\sum_{u\in\cU_n}\alpha_{n,u}=1$. Unassociated users have zero power. The received signal of user $u$ is
\begingroup\thinmuskip=1mu\medmuskip=1mu\thickmuskip=3mu
\begin{align}\label{receive_signal}
&r_{u} =  \underbrace{\textstyle \sum\limits_{n\in\cN}\phi_{n,u}\sum\limits_{m\in\cM_n}\xi_{n,m}\sqrt{\tilde{P}_{n,m}\alpha_{n,u}}h_{n,m,u}s_u}_{\text{Desired Signal}}\nonumber\\
&+\underbrace{\textstyle \sum\limits_{n\in\cN}\phi_{n,u}\sum\limits_{\substack{u'\in\cU_n \\ u'\neq u}}\sum\limits_{m\in\cM_n}\xi_{n,m}\sqrt{\tilde{P}_{n,m}\alpha_{n,u'}}h_{n,m,u}s_{u'}}_{\text{Intra-waveguide Interference}}\nonumber\\
 &+\underbrace{\textstyle \sum\limits_{n\in\cN}(1-\phi_{n,u})\sum\limits_{u'\in\cU_n }\sum\limits_{m\in\cM_n}\xi_{n,m}\sqrt{\tilde{P}_{n,m}\alpha_{n,u'}}h_{n,m,u}s_{u'}+z_u}_{\text{Inter-waveguide Interference plus Noise}}
\end{align}
\endgroup
where $\cU_n=\{u\in \cU:\phi_{n,u}=1\}$ is the set of users served by waveguide $n$. 
$z_u$ is the received additive white Gaussian noise (AWGN) at user $u$ with zero mean and variance $\sigma^2$.
$\tilde{P}_{n,m}$ is the transmit power of the PA $m$ on waveguide $n$.
We assume that the waveguide power $P_n$ is equally split among its activated PAs, and hence for all $m\in \cM_n$ we have
\begin{align}\label{PA_power}
\tilde{P}_{n,m}=\left\{
\begin{array}{ll}
\frac{P_{n}}{|\tilde{\cM}_n|} & {\mathrm{if}}\ \tilde{\cM}_n\ne \emptyset,\\
0 & {\mathrm{otherwise}},
\end{array}
\right.
\end{align}
where $\tilde{\cM}_n=\{m\in\cM_n:\xi_{n,m}=1\}$ is the set of activated PAs on waveguide $n$.
This equal splitting across PAs does not imply equal power allocation among users. The user power fractions $\alpha_{n,u}$ are optimized to meet their individual rate requirements and are common to all active PAs on waveguide $n$.
According to \eqref{receive_signal} and \eqref{PA_power}, the received SINR of user $u$ associated with waveguide $n$ can be obtained as \eqref{SINR_org} shown on the top of next page, 
\begin{figure*}
    \begin{align}\label{SINR_org}
    \textstyle\gamma_{n,u} &= \frac{\alpha_{n,u}\left|\sum_{m\in \tilde{M}_n}\sqrt{\tilde{P}_{n,m}}h_{n,m,u}\right|^2}{\sum\nolimits_{u'\in\cU_n, u'\neq u}\alpha_{n,u'}\left|\sum_{m\in \tilde{M}_n}\sqrt{\tilde{P}_{n,m}}h_{n,m,u}\right|^2+\sum\nolimits_{n'\in\cN }(1-\phi_{n',u})\left|\sum_{m\in \tilde{M}_{n'}}\sqrt{\tilde{P}_{n',m}}h_{n',m,u}\right|^2+\sigma^2}\nonumber\\
    & = \frac{|H_{n,u}(\tilde{\cM}_n)|^2P_n\alpha_{n,u}}{|H_{n,u}(\tilde{\cM}_n)|^2P_n\sum\nolimits_{u'\in\cU_n, u'\neq u} \alpha_{n,u'}+\sum\nolimits_{n'\in\cN }(1-\phi_{n',u})P_{n'}|H_{n',u}(\tilde{\cM}_{n'})|^2+\sigma^2}.
\end{align}
\hrulefill
\end{figure*}
where
\begin{equation}\label{eq:general_eff_channel}
\textstyle H_{n,u}(\tilde{\cM}_n)\triangleq\frac{1}{\sqrt{|\tilde{\cM}_n|}}\sum_{m\in\tilde{\cM}_n}h_{n,m,u},\quad \tilde{\cM}_n\ne\emptyset
\end{equation}
is the effective channel gain from waveguide $n$ to user $u$ with $H_{n,u}(\emptyset)=0$. 
The receiver applies SIC to remove the intra-waveguide signals decoded before its own. For user $u\in\cU_n$, dividing the received inter-waveguide interference and noise power by this gain from its serving waveguide gives
\begin{align}
\textstyle \label{eq:I_nu}
    I_{n,u} \triangleq \frac{\sum_{n'\in\cN}(1-\phi_{n',u})P_{n'}|H_{n',u}(\tilde{\cM}_{n'})|^2+\sigma^2}{|H_{n,u}(\tilde{\cM}_n)|^2}.
\end{align}
This normalization allows the SINR to be expressed directly in terms of user transmit powers $P_n\alpha_{n,u}$ and determines the SIC order in the following Eq. \eqref{ieq:I_and_Order}.

Let $\Pi_n=\{\pi_n\}$ contain all permutations of $\cU_n$. 
According to \cite{Fu2017Distributed}, the optimal decoding order for power minimization $\tilde{\pi}_n\in \Pi_n$ satisfies
\begin{align}\label{ieq:I_and_Order}
    I_{n,\tilde{\pi}_n(1)}\ge I_{n,\tilde{\pi}_n(2)}\ge \cdots \ge I_{n,\tilde{\pi}_n(|\cU_n|)}.
\end{align}
With the NOMA scheme, the data rate of user $u$ associated with waveguide $n$ can be derived as
\begin{align}\label{eq:NOMA_rate}
    R_{n,u} = W\log_2(1+\bar{\gamma}_{n,u}),
\end{align}
where
\begin{align}
\textstyle \label{eq:NOMA_SINR}
    \bar{\gamma}_{n,u} = \frac{P_n\alpha_{n,u}}{\sum_{i=\tilde{\pi}_n^{-1}(u)+1}^{|\cU_n|}P_n\alpha_{n,\tilde{\pi}_n(i)}+I_{n,u}}
\end{align}
is the optimal SINR conditioned on $\tilde{\pi}_n$.
$W$ is the system bandwidth.
$\tilde{\pi}_n^{-1}(\cdot)$ is the inverse function of $\tilde{\pi}_n(\cdot)$.

We minimize total transmit power by jointly optimizing power fractions $\bm\alpha=(\alpha_{n,u})_{n\in\cN,u\in\cU}$, waveguide powers $\bm P=(P_n)_{n\in\cN}$, association $\bm\phi=(\phi_{n,u})_{n\in\cN,u\in\cU}$, and activation $\bm\xi=(\xi_{n,m})_{n\in\cN,m\in\cM}$.

The joint optimization problem is formulated as
\begingroup\interdisplaylinepenalty=10000\setlength{\jot}{2pt}
\begin{align}
\textstyle
&\textstyle \cP_{1}:~\min_{\bm{\alpha},\bm{P},\bm{\phi},\bm{\xi}}\sum_{n=1}^N P_n\nonumber\\
\textstyle
\text{s.t.}~&\textstyle \text{C1}:\sum_{n\in\cN}\phi_{n,u}=1,~u\in\cU,\nonumber\\
\textstyle
&\textstyle \text{C2}:\sum_{u\in\cU}\phi_{n,u}\le \bar{U},~n\in\cN,\nonumber\\
\textstyle
&\textstyle \text{C3}:\sum_{u\in\cU_n}\alpha_{n,u}=\min\left\{1,\sum_{u\in\cU}\phi_{n,u}\right\},~\forall n\in\cN\nonumber\\
\textstyle
&\textstyle \text{C4}:0\le\alpha_{n,u}\le\phi_{n,u},~n\in\cN,u\in\cU,\nonumber\\
\textstyle
&\textstyle \text{C5}:P_n\ge 0,~n\in\cN,\nonumber\\
\textstyle
&\textstyle \text{C6}:R_{n,u}\ge R_{u}^{\text{c}},~n\in\cN,u\in\cU_n,\nonumber\\
\textstyle
&\textstyle \text{C7}:\phi_{n,u}\in\{0,1\},~n\in\cN,u\in\cU,\nonumber\\
\textstyle
&\textstyle \text{C8}:\xi_{n,m}\in\{0,1\},~n\in\cN,m\in\cM_n,\nonumber\\
\textstyle
&\textstyle \text{C9}:\xi_{n,m}\le \sum_{u\in\cU}\phi_{n,u},\forall n\in\cN, m\in\cM_n,\nonumber\\
\textstyle
&\textstyle \text{C10}:\sum_{m\in\cM_n}\xi_{n,m}\ge\phi_{n,u}~\forall n\in\cN,u\in\cU_n,\nonumber
\end{align}
\endgroup
where $R_u^{\mathrm c}$ is user $u$'s target rate. C1--C2 and C7 constrain association. C3--C6 impose power normalization and QoS, while C8--C10 couple activation to waveguide use. The resulting problem is a mixed-integer nonlinear program.

\section{Theoretical Analysis and Optimization for Single-Waveguide Scenario}\label{Sec:SW}
In this section, we perform theoretical performance analysis and optimization of problem $\cP_1$ in the single-waveguide case, i.e., $N=1$, which enables us to fully explore its fundamental properties and provides analytical insights for the subsequent extension to general multi-waveguide scenarios.
For $N=1$, all $U\le\bar U$ users share one waveguide. We drop its index and write $h_{m,u}=h_{1,m,u}$, $\cM=\cM_1$, $\tilde{\cM}=\tilde{\cM}_1$, $P=P_1$, $\alpha_u=\alpha_{1,u}$, and $H_u(\tilde{\cM})=H_{1,u}(\tilde{\cM}_1)$, which is the effective channel gain given in \eqref{eq:general_eff_channel}.
Without inter-waveguide intereferenc, \eqref{eq:I_nu} reduces to
\begin{equation}\label{eq:I_single}
I_u(\tilde{\cM})=\frac{\sigma^2}{|H_u(\tilde{\cM})|^2}.
\end{equation}
The SIC order $\tilde\pi$ sorts these terms in nonincreasing order, as in \eqref{ieq:I_and_Order}. It is recomputed for each activation set. We abbreviate $P^\star(\tilde{\cM},\tilde\pi)$ as $P^\star(\tilde{\cM})$ when this induced order is understood. The user rates follow from Eqs. \eqref{eq:NOMA_rate}--\eqref{eq:NOMA_SINR} with the waveguide index omitted.
\subsection{Optimal Power Control}
To simplify power optimization, let $P^{\mathrm U}_u=P\alpha_u$ denote the power allocated to user $u$. Since $\sum_{u=1}^U\alpha_u=1$, the waveguide power satisfies $P=\sum_{u=1}^U P^{\mathrm U}_u$. Conversely, any nonnegative user power allocation with $P>0$ determines the fractions through $\alpha_u=P^{\mathrm U}_u/P$. Thus, jointly optimizing $P$ and $\{\alpha_u\}$ is equivalent to optimizing $\{P^{\mathrm U}_u\}$, with the same total power and user rates. For fixed $\tilde{\cM}$ and $\tilde\pi$, the resulting problem is
\begin{align}
\textstyle
&\textstyle \cP_{2}:~\min\limits_{\{P^{\mathrm{U}}_{\tilde{\pi}(u)}\}}\sum\limits_{u=1}^U P^{\mathrm{U}}_{\tilde{\pi}(u)}\nonumber\\
\textstyle
\text{s.t.}~
&\textstyle \text{C11}:P^{\mathrm{U}}_{\tilde{\pi}(u)}\ge \Gamma_{{\tilde{\pi}(u)}}\left(\sum\limits_{i>u}P^{\mathrm{U}}_{\tilde{\pi}(i)}+I_{\tilde{\pi}(u)}(\tilde{\cM})\right),\nonumber\\
\textstyle
&\textstyle \text{C12}:P^{\mathrm{U}}_{\tilde{\pi}(u)}\ge0.\nonumber
\end{align}
Here $u=1,\ldots,U$ indexes decoding positions in C11--C12, and $\Gamma_u\triangleq 2^{R_u^{\mathrm{c}}/W}-1$ for each $u$.
The constraint C11 follows C6 in $\cP_1$.
The following lemma solves $\cP_2$ in closed form.
\begin{myle}\label{Lemma:opt_P_SW}
    For any nonempty $\tilde{\cM}\subseteq \cM$ with $0<I_u(\tilde{\cM})<+\infty$ for all $u$, finite nonnegative targets $\Gamma_u$, and decoding order $\tilde{\pi}$ satisfying \eqref{ieq:I_and_Order}, the unique optimal solution of $\cP_2$ satisfies all rate constraints with equality, and the minimum total transmit power is
    \begin{align}
\textstyle \label{eq:opt_P_SW}
        P^{\star}(\tilde{\cM},\tilde{\pi})&\textstyle =\sum_{u=1}^U\Gamma_{{\tilde{\pi}(u)}}I_{\tilde{\pi}(u)}(\tilde{\cM})\prod_{i=1}^{u-1}(1+\Gamma_{{\tilde{\pi}(i)}})\nonumber\\
\textstyle
        &\textstyle =\sum_{u=1}^U\Gamma_{{\tilde{\pi}(u)}}I_{\tilde{\pi}(u)}(\tilde{\cM})2^{\frac{1}{W}\sum_{i<u}R_{\tilde{\pi}(i)}^{\mathrm{c}}}.
    \end{align}
    If $P^\star(\tilde{\cM},\tilde\pi)>0$, the optimal power fractions are
    \begin{align}\label{opt_alpha}
\textstyle
        \alpha_{\tilde{\pi}(u)}= \frac{\Gamma_{{\tilde{\pi}(u)}}\left(\sum_{i>u}P^{\star}(\tilde{\cM},\tilde{\pi})\alpha_{\tilde{\pi}(i)}+I_{\tilde{\pi}(u)}(\tilde{\cM})\right)}{P^{\star}(\tilde{\cM},\tilde{\pi})},
    \end{align}
    backward from $\alpha_{\tilde{\pi}(U)} = \frac{\Gamma_{{\tilde{\pi}(U)}}I_{\tilde{\pi}(U)}(\tilde{\cM})}{P^{\star}(\tilde{\cM},\tilde{\pi})}$. If all targets are zero, $P^\star=0$ and any nonnegative fractions summing to one are admissible.
\end{myle}
\begin{proof}
Let $T_u=\sum_{i\ge u}P^{\mathrm U}_{\tilde\pi(i)}$ and $T_{U+1}=0$. Starting from user $U$, set each rate constraint to equality. Backward induction shows that every feasible allocation is componentwise no smaller than this allocation. The claim holds for user $U$, and larger powers for users $i>u$ can only increase the required power of user $u$. The resulting allocation is therefore the unique minimum. Expanding the recursion $T_u=(1+\Gamma_{\tilde\pi(u)})T_{u+1}+\Gamma_{\tilde\pi(u)}I_{\tilde\pi(u)}$ gives \eqref{eq:opt_P_SW}.
\end{proof}
\subsection{Optimal PA Activation}
Lemma~\ref{Lemma:opt_P_SW} reduces antenna activation optimization to
\begin{equation}
\cP_3:\quad \min_{\emptyset\ne\tilde{\cM}\subseteq\cM}P^\star(\tilde{\cM}),
\end{equation}
where $P^\star(\tilde{\cM})$ evaluates each activated PA set $\tilde{\cM}$ with the optimal decoding order. 
We first exploit the single-user structure to derive the global optimal in polynomial time, then develop multi-user search methods.
\subsubsection{Single-User Case}
We first focus on the single-user case ($U = 1$) and characterize the optimal activation set.
We drop the user index and write $H_1(\tilde{\cM})$ as $H(\tilde{\cM})$.
Writing $\Gamma = 2^{R^{\mathrm{c}}/W}-1$, the objective function of $\cP_3$ becomes
\begin{align}\label{optP_SWSU}
    P^\star (\tilde{\cM})=\frac{\sigma^2\Gamma}{|H(\tilde{\cM})|^2}
\end{align}
according to \eqref{eq:I_single} and \eqref{eq:opt_P_SW}.
Since $\sigma^2\Gamma>0$ is independent of $\tilde{\cM}$, the optimal solution to $\cP_3$ is also the maximizer of  $|H(\tilde{\cM})|^2$.
The following lemma provides an exact necessary and sufficient condition for whether activating an additional PA decreases the required power.
\begin{myle}\label{le:structure}
Suppose $U=1$, $\Gamma>0$, and $\sigma^2>0$.
For a nonempty activation set $\tilde{\cM}\subseteq\cM$, and any inactive PA $m\in\cM\setminus \tilde{\cM}$, adding $m$ strictly decreases the minimum required power if and only if
\begin{equation}\label{eq:criterion}
|h_m|^2+2\sqrt{|\tilde{\cM}|}\mathrm{Re}\{H^*(\tilde{\cM})h_m\}>|H(\tilde{\cM})|^2.
\end{equation}
Here $P^\star(\tilde{\cM})=\sigma^2\Gamma/|H(\tilde{\cM})|^2$ for $|H(\tilde{\cM})|>0$, and $P^\star(\tilde{\cM})=+\infty$ when $|H(\tilde{\cM})|=0$.
\end{myle}
\begin{proof}
Adding $m$ increases the effective gain precisely when
$|\sqrt{|\tilde{\cM}|}H(\tilde{\cM})+h_m|^2/(|\tilde{\cM}|+1)>|H(\tilde{\cM})|^2$.
Expanding the squared magnitude and rearranging yields \eqref{eq:criterion}.
\end{proof}
Lemma~\ref{le:structure} quantifies the tradeoff between coherent combining and power splitting. The added PA's individual gain and coherent cross term must together compensate for the loss from sharing power among more active PAs.
In the following, we assume $\Gamma>0$, $\sigma^2>0$, and $\max_m|h_m|>0$, so a finite optimum exists.
Before designing an optimal algorithm to solve $\cP_3$, we characterize the property of every globally optimal activation set in the following theorem.
\begin{figure}[t]
    \centering
    \includegraphics[width=0.31\textwidth]{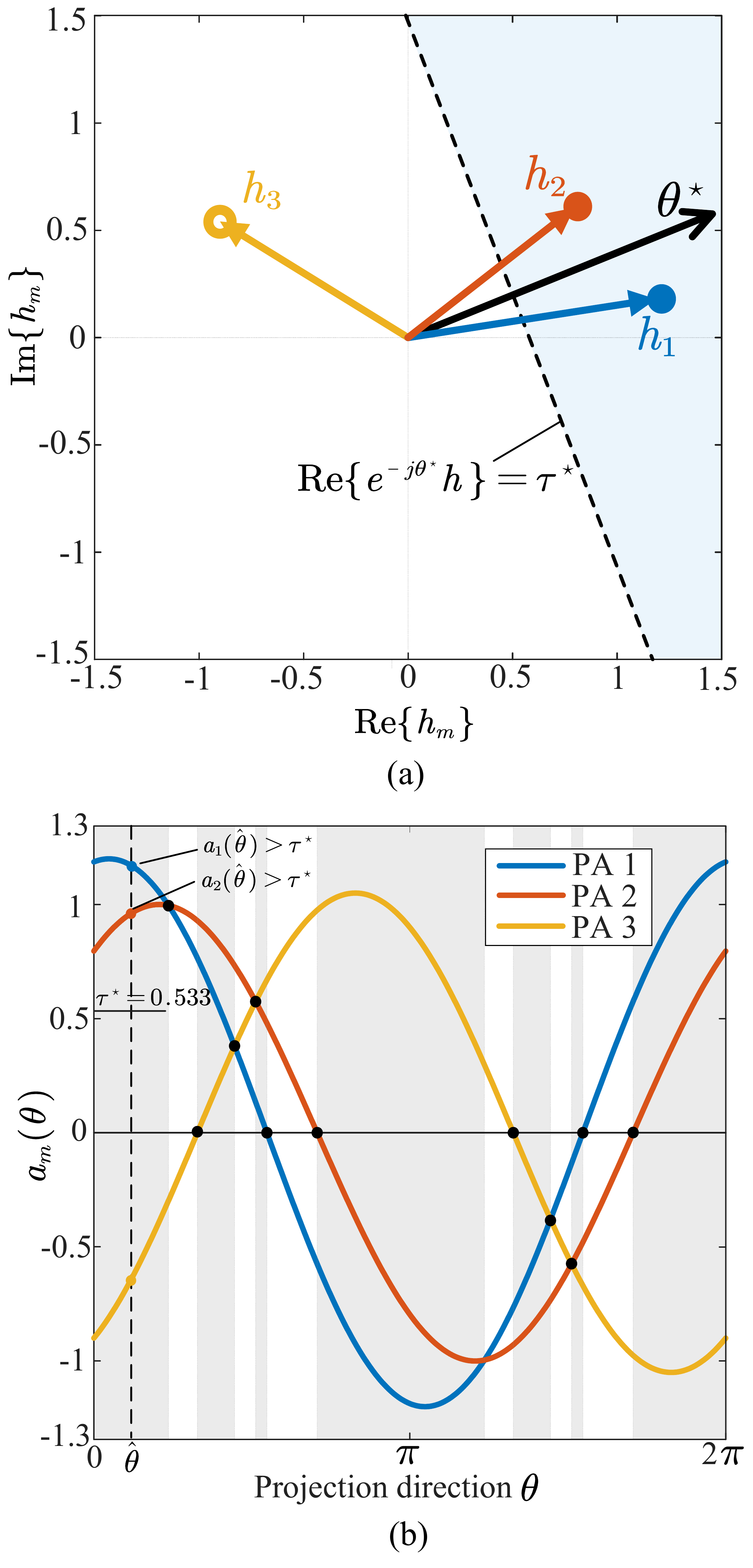}
    \caption{Geometric interpretation for single-user PA activation. (a) The separating line of Theorem 3. (b) Projection curves and the breakpoints of Proposition 4.
      $h_1 = 1.2e^{0.15j},\ h_2 = e^{0.65j},\ h_3=1.05e^{2.6j}$.}
    \label{Figure_2}
\end{figure}

\begin{myth}\label{thm:threshold}
For $\theta \in [0, 2\pi)$, define the projection
\begin{equation}\label{eq:projection}
a_m(\theta)\triangleq\mathrm{Re}\{e^{-j\theta}h_m\}.
\end{equation}
For any globally optimal activation set $\tilde{\cM}^\star$, let $\theta^\star=\arg H(\tilde{\cM}^\star)\mod 2\pi $. Then
\begin{equation}
\textstyle \label{eq:threshold}
\tilde{\cM}^\star=\left\{m\in\cM:
 a_m(\theta^\star)>\frac{|H(\tilde{\cM}^\star)|}{2\sqrt{|\tilde{\cM}^\star|}}\right\}.
\end{equation}
Every excluded PA satisfies the strict opposite inequality.
\end{myth}
\begin{proof}
See Appendix~\ref{app:threshold}.
\end{proof}

Fig.~\ref{Figure_2}(a) illustrates the separating line normal to the resultant direction. Every selected channel lies strictly on one side of this line, while every excluded channel lies on the other. Selection therefore depends on the projection along the resultant direction, rather than channel magnitude alone. Since the selected set also determines this direction, testing one prescribed direction is insufficient. Proposition~\ref{prop:sweep} resolves this dependence through a finite search.

\begin{myprop}\label{prop:sweep}
For $z\ne0$, define
\begin{equation}\label{eq:isolated_events}
\mathcal B(z)\triangleq
\{(\arg z+\pi/2)\bmod 2\pi,
 (\arg z+3\pi/2)\bmod 2\pi\}.
\end{equation}
Let the set of isolated breakpoints be
\begin{equation}\label{eq:breakpoints}
\Theta=
\bigcup_{m:h_m\ne0}\mathcal B(h_m)
\ \cup\!
\bigcup_{\substack{m<n\\h_m\ne h_n}}\mathcal B(h_m-h_n).
\end{equation}
Then $|\Theta|\le M^2+M$. Between two consecutive breakpoints on the circle, both the projection ordering and the positive-projection set remain unchanged.
Let $\mathcal S(\theta)$ consist of all nonempty prefixes of that ordering restricted to PAs with $a_m(\theta)>0$. Then
\begin{equation}
\textstyle \label{eq:sweep_opt}
\min_{\emptyset\ne \tilde{\cM}\subseteq\cM}P^\star( \tilde{\cM})
=\min_{\theta\in[0,2\pi)}\ \min_{ \tilde{\cM}\in\mathcal S(\theta)}P^\star( \tilde{\cM}),
\end{equation}
where a minimum over an empty candidate family is $+\infty$.

\end{myprop}
\begin{proof}
See Appendix~\ref{app:sweep}.
\end{proof}

Fig.~\ref{Figure_2}(b) illustrates the zero and pairwise projection crossings that form $\Theta$. Algorithm~\ref{alg:sweep} sorts the positive projections at one midpoint per interval and evaluates every prefix using its actual complex channel sum. The midpoint determines only the projection ordering. Each objective is computed from the original complex channels, so the sweep does not approximate their phases. Proposition~\ref{prop:sweep} ensures that the resulting candidate family contains a globally optimal set. Sorting $\cO(M^2)$ breakpoints costs $\cO(M^2\log M)$. Each interval requires $\cO(M\log M)$ sorting and $\cO(M)$ cumulative-sum evaluation. The total complexity is $\cO(M^3\log M)$.

\begin{algorithm}[!t]
\caption{Exact Optimal Activation for $U = 1$}
\label{alg:sweep}
\begin{algorithmic}[1]
\REQUIRE Channels $\{h_m\}_{m=1}^M$; $\Gamma>0$; $\sigma^2>0$.
\ENSURE Optimal set $\tilde{\cM}^\star$ and required power $P^\star$
.
\STATE $\tilde{\cM}^\star\leftarrow\emptyset$; $P^\star\leftarrow+\infty$.

\STATE Construct $\Theta$ using \eqref{eq:breakpoints}; remove duplicate angles and sort as $\theta_1<\cdots<\theta_K$.
\STATE $\theta_{K+1}\leftarrow\theta_1+2\pi$.
\FOR{$\ell=1,\ldots,K$}
    \STATE $\hat\theta\leftarrow((\theta_\ell+\theta_{\ell+1})/2)\bmod 2\pi$.
    \STATE Sort $a_m(\hat\theta)$ in decreasing order, breaking ties by PA index, and retain the positive entries $(m_{(1)},\ldots,m_{(q)})$.
    \STATE $Z \leftarrow 0$.
    \FOR{$i=1,\ldots,q$}
        \STATE $Z \leftarrow Z + h_{m_{(i)}}$; $P_i \leftarrow \sigma^2 \Gamma i / |Z|^2$.
        \IF{$P_i < P^\star$}
            \STATE $P^\star \leftarrow P_i$; $\tilde{\cM}^\star\leftarrow\{m_{(1)},\ldots,m_{(i)}\}$.
        \ENDIF
    \ENDFOR
\ENDFOR
\RETURN $\tilde{\cM}^\star,P^\star$.
\end{algorithmic}
\end{algorithm}

\subsubsection{Multi-User Case}
For $U \ge 2$, the objective in \eqref{eq:opt_P_SW} depends on all users' resultants, and a single projection direction does not provide the characterization in Theorem~\ref{thm:threshold}. We therefore propose a refined B\&B to find a global optimum and a low-complexity GLS method to find a sub-optimal solution.

We represent a B\&B node as $(\tilde{\cM},{\cM}_{\mathrm{c}})$, where $\tilde{\cM}$ contains selected PAs and ${\cM}_{\mathrm{c}}\subseteq\cM\setminus \tilde{\cM}$ contains undecided PAs.
The remaining PAs in $\cM\setminus(\tilde{\cM}\cup {\cM}_{\mathrm{c}})$ have been excluded and cannot re-enter a descendant.
To accelerate the pruning process of B\&B, we derive the following lower bounds on the transmit power of the waveguide.
\begin{myle}[Combined lower bound for a B\&B node]\label{lem:bound}
For each user $u$ and a given cardinality $k$, let ${\cM}_{\mathrm{c},u}^{\max}$ be a subset of ${\cM}_{\mathrm{c}}$ containing the indices of PAs with the largest channel magnitudes $|h_{m,u}|$, i.e.,
\begin{align}
\mathcal M_{\mathrm c,u}^{\max}(k)
\in
\arg\max_{\substack{
\mathcal S\subseteq\mathcal M_{\mathrm c}\\
|\mathcal S|=k}}
\sum_{m\in\mathcal S}|h_{m,u}|.
\end{align}
and define
\begin{equation}\label{eq:bound_denominator}
\textstyle D_u(k)=\left(\left|\sum_{m\in \tilde{\cM}}h_{m,u}\right|+\sum_{m\in {\cM}_{\mathrm{c},u}^{\max}(k)}\left|h_{m,u}\right|\right)^2.
\end{equation}
Every superset $\tilde{\cM}^+=\tilde{\cM}\cup {\cM}_{\mathrm{c}}^-$, where ${\cM}_{\mathrm{c}}^-\subseteq {\cM}_{\mathrm{c}}$ with $|{\cM}_{\mathrm{c}}^-|=k$ satisfies
\begin{align}
\textstyle \label{eq:bound}
P^\star(\tilde{\cM}^+)&\textstyle \ge L_{1}(\tilde{\cM}^+)\triangleq\frac{\sigma^2(|\tilde{\cM}|+k)\big(\prod_{u\in\cU}(1+\Gamma_u)-1\big)}
{\max_{u\in\cU}D_u(k)},
\end{align}
\begin{align}
\textstyle
P^\star(\tilde{\cM}^+)\ge L_{2}(\tilde{\cM}^+)
\triangleq\sigma^2(|\tilde{\cM}|+k)\sum_{u\in\cU}\frac{\Gamma_u}{D_u(k)}.
\label{eq:bound_separable}
\end{align}
Consequently, a valid lower bound for every B\&B node is
\begin{equation}
\textstyle \label{eq:bound_combined}
P^{\mathrm{LB}}(\tilde{\cM},{\cM}_{\mathrm{c}})=
\min_{{\cM}_{\mathrm{c}}^{-}\subseteq {\cM}_{\mathrm{c}}}
\max\{L_{1}(\tilde{\cM}^+),L_{2}(\tilde{\cM}^+)\}.
\end{equation}
Only nonempty completions are admissible. A zero gain bound for a positive-rate user gives infinite required power. Both bounds depend on the undecided subset only through $k$. Thus, \eqref{eq:bound_combined} checks at most $|\cM_{\mathrm c}|+1$ cardinalities, rather than enumerating subsets.
\end{myle}
\begin{proof}
See Appendix~\ref{app:bnb_bound}.
\end{proof}

Algorithm~\ref{alg:bnb} starts from the GLS solution and explores an include/exclude tree. It branches in decreasing order of $\max_u|h_{m,u}|$, visiting the include branch first. A node is pruned when \eqref{eq:bound_combined} cannot improve the best known power. The bound preserves global optimality upon complete search. The worst-case complexity remains exponential in $M$.

\begin{algorithm}[!t]
\caption{Exact Optimal Activation for $U \ge 2$ (B\&B)}
\label{alg:bnb}
\begin{algorithmic}[1]
\REQUIRE Channels $\{h_{m,u}\}$, targets $\{\Gamma_u\}$, and $\sigma^2$.
\ENSURE Optimal set $\tilde{\cM}^\star$ and minimum required power $P^\star$.
\STATE Obtain $\tilde{\cM}_{\mathrm{GLS}},P_{\mathrm{GLS}}$ from Algorithm~\ref{alg:gls}; set $\tilde{\cM}^\star\leftarrow \tilde{\cM}_{\mathrm{GLS}}$, $P^\star\leftarrow P_{\mathrm{GLS}}$.
\STATE Initialize a Last-In-First-Out stack $\mathcal L$ with $(\emptyset,\cM)$.
\WHILE{$\mathcal L$ is not empty}
    \STATE Pop a node $(\tilde{\cM},{\cM}_{\mathrm{c}})$ from $\mathcal L$.
    \IF{$\tilde{\cM}\ne\emptyset$}
        \STATE Sort $I_u(\tilde{\cM})$ to obtain $\tilde\pi$ and evaluate \eqref{eq:opt_P_SW}.
        \IF{$P^\star(\tilde{\cM},\tilde\pi)<P^\star$}
            \STATE $P^\star\leftarrow P^\star(\tilde{\cM},\tilde\pi)$; $\tilde{\cM}^\star\leftarrow \tilde{\cM}$.
        \ENDIF
    \ENDIF
    \IF{${\cM}_{\mathrm{c}}\ne\emptyset$}
        \STATE Compute $P^{\mathrm{LB}}(\tilde{\cM},{\cM}_{\mathrm{c}})$ using \eqref{eq:bound_combined}.
        \IF{$P^{\mathrm{LB}}(\tilde{\cM},{\cM}_{\mathrm{c}})<P^\star$}
            \STATE Let $m=\arg\max_{m'\in {\cM}_{\mathrm{c}}}\max_{u\in\mathcal U}|h_{m',u}|$.
            \STATE Push onto $\mathcal L$ the nodes $(\tilde{\cM},{\cM}_{\mathrm{c}}\setminus\{m\})$ and $(\tilde{\cM}\cup\{m\},{\cM}_{\mathrm{c}}\setminus\{m\})$.
        \ENDIF
    \ENDIF
\ENDWHILE

\RETURN $\tilde{\cM}^\star,P^\star$.
\end{algorithmic}
\end{algorithm}

For larger instances, Algorithm~\ref{alg:gls} starts from the closest-to-user PAs, adds PAs with positive marginal gains, and applies best-improvement add/remove/swap moves. Each candidate uses \eqref{eq:opt_P_SW} for evaluation. The greedy phase requires $\cO(M^2)$ evaluations. Each local-search pass also examines $\cO(M^2)$ candidates. The total cost further depends on the number of passes and the evaluator cost. GLS initializes B\&B and supplies activation candidates for the coupled multi-waveguide search in the next section.

\begin{algorithm}[!t]
\caption{Greedy Local Search for Activation Optimization with $U\ge2$}\label{alg:gls}
\begin{algorithmic}[1]
\REQUIRE Channels $\{h_{m,u}\}$, targets $\{\Gamma_u\}$, and $\sigma^2$.
\ENSURE Local optimum $\tilde{\cM}_{\mathrm{GLS}}$ and power $P_{\mathrm{GLS}}$.
\STATE Initialize $\tilde{\cM}$ as the union of the closest PAs to all users.
\WHILE{adding an inactive PA reduces \eqref{eq:opt_P_SW}}
\STATE Add the PA giving the largest power decrease.
\ENDWHILE
\REPEAT
\STATE Evaluate all nonempty sets obtained by adding, removing, or swapping one PA, using \eqref{eq:opt_P_SW}.
\STATE Replace $\tilde{\cM}$ by the best candidate if it lowers power.
\UNTIL{no move lowers power}
\RETURN $\tilde{\cM}_{\mathrm{GLS}}\leftarrow\tilde{\cM}$, $P_{\mathrm{GLS}}\leftarrow P^\star(\tilde{\cM})$.
\end{algorithmic}
\end{algorithm}

\begingroup

\section{Theoretical Analysis and Optimization for Multi-Waveguide Scenario}
\label{sec:multi_waveguide}
In this section, we will conduct analysis and optimization for problem $\cP_1$ in multi-waveguide scenarios. 
For the number of waveguide $N\ge2$, activation changes both desired channels and inter-waveguide interference. We first evaluate power for a fixed discrete configuration, then jointly update activation and association based on the single-waveguide methods.

\subsection{Optimal Power Control under a Fixed Configuration}
Let $\mathcal D\triangleq(\bm\phi,\bm\xi)$ denote a discrete configuration satisfying C1, C2, and C7--C10, and define $\cN_+\triangleq\{n:\cU_n\ne\emptyset\}$.
An unused waveguide has $P_n=0$ and $\tilde{\cM}_n=\emptyset$. 
We write $P^{\mathrm U}_{n,u}= P_n\alpha_{n,u}$ for the user transmit power. For $n\in\cN_+$ and $u\in\cU_n$, we rewrite the normalized interference plus noise in \eqref{eq:I_nu} as
\begin{equation}
\textstyle \label{eq:mw_noise}
I_{n,u}(\bm P)=\frac{\sum_{\ell\in\cN_+\setminus\{n\}}P_\ell |H_{\ell,u}|^2+\sigma^2}{|H_{n,u}|^2},
\end{equation}
which determines the optimal decoding order of users associated with waveguide $n$ according to \eqref{ieq:I_and_Order}.
Furthermore, Lemma~\ref{Lemma:opt_P_SW} shows that the minimum transmit power of each waveguide is dependent on its decoding order.
Therefore, the powers and decoding orders must be determined jointly.

For an arbitrary order $\pi_n\in\Pi_n$, define
\begin{align}
\textstyle \label{eq:mw_beta}
\beta_{n,u}(\pi_n)&\textstyle \triangleq\Gamma_u
\prod_{i<\pi_n^{-1}(u)}(1+\Gamma_{\pi_n(i)}).
\end{align}
By the single-waveguide power allocation result in Lemma~\ref{Lemma:opt_P_SW}, the minimum power required by waveguide $n$ for given $\bm P_{-n}=(P_{n'})_{n'\in \cN_+\setminus\{n\}}$ is
\begin{align}
\textstyle \label{eq:mw_map}
T_{\mathcal D,n}(\bm P)&\textstyle =\sum_{u\in \cU_n}\beta_{n,u}(\tilde{\pi}_n(\bm P_{-n}))I_{n,u}(\bm P),\nonumber\\
\textstyle
&\textstyle =\min_{\pi_n\in\Pi_n}\sum_{u\in \cU_n}\beta_{n,u}(\pi_n)I_{n,u}(\bm P)
\end{align}
where $\tilde{\pi}_n(\bm P_{-n})$ is the optimal decoding order given in \eqref{ieq:I_and_Order}. 

Let $\bm T_{\mathcal D}(\bm P)=(T_{\mathcal D,n}(\bm P))_{n\in \cN_+}$.
For fixed $\mathcal D$, the continuous part of $\cP_1$ is equivalent to
\begingroup\interdisplaylinepenalty=10000
\begin{align}
\cP_4(\mathcal D):\quad
&\min_{\bm P\ge\bm0}\ \sum_{n\in\cN_+}P_n\nonumber\\
\text{s.t.}\quad &\bm P\ge\bm T_{\mathcal D}(\bm P).\label{p_cst}
\end{align}
\endgroup
The inequality \eqref{p_cst} is componentwise on $\cN_+$.
We omit the power allocation coefficient $\{\alpha_{n,u}\}$ in $\cP_4$ as once $\bm P$ is determined, the optimal $\{\alpha_{n,u}\}$ can be obtained by using \eqref{opt_alpha} in each waveguide. 

To characterize the feasibility of $\cP_4(\cD)$, we exploit the affine structure of the required-power expressions under fixed decoding orders.
For an order tuple ${\bm \pi}=({\pi}_n)_{n\in\cN_+}$, define a nonnegative matrix $\mathbf B^{\bm \pi}\in \mathbb{R}^{|\cN_+|\times|\cN_+|}$ and a positive vector $\mathbf b^{\bm \pi} \in \mathbb{R}^{|\cN_+|\times1}$, indexed by the serving waveguides in a fixed order. Their entries are
\begin{align}
B^{\bm \pi}_{n\ell}&=\begin{cases}
\textstyle\sum_{u\in\cU_n}\beta_{n,u}(\pi_n)\frac{|H_{\ell,u}|^2}{|H_{n,u}|^2},&\ell\ne n,\\
0,&\ell=n,
\end{cases}\label{eq:mw_matrix}\\
b^{\bm \pi}_n&=\sigma^2\sum_{u\in\cU_n}\frac{\beta_{n,u}(\pi_n)}{|H_{n,u}|^2}.
\label{eq:mw_noise_vector}
\end{align}
According to \eqref{eq:mw_noise} and \eqref{eq:mw_beta}, constraint \eqref{p_cst} is equivalent to
\begin{align}
   \exists \bm \pi: \quad (\mathbf{I}-\mathbf B^{\bm \pi})\bm P\ge \mathbf b^{\bm \pi},
\end{align}
where $\mathbf I$ is the identity matrix. The following theorem relates feasibility to the fixed-order spectral radii.
\begin{myth}[Feasibility and optimal power]
\label{thm:uncapped_power}
For fixed $\cD$, positive rate targets, positive noise power, and positive associated desired-channel gains, $\cP_4(\cD)$ is feasible if and only if
\begin{equation}
\exists \bm \pi:\quad \rho(\mathbf B^{\bm \pi})<1,
\label{eq:uncapped_spectral_condition}
\end{equation}
where $\rho(\cdot)$ denotes spectral radius. Whenever feasible, its unique optimum $\bm P^\star(\cD)$ is the unique fixed point of $\bm T_\cD$ and is componentwise no greater than every feasible power vector.
Starting from $\bm P^{(0)}=\bm 0$, the iteration
\begin{equation}
\bm P^{(t+1)}=\bm T_\cD(\bm P^{(t)})
\label{eq:uncapped_fixed_point_iteration}
\end{equation}
converges monotonically to the optimum whenever feasible.

\end{myth}
\begin{proof}
See Appendix~\ref{app:power}.
\end{proof}
Algorithm~\ref{alg:mw_power} combines the increasing fixed-point iterates with a feasible fixed-order solution whenever $\rho(\mathbf B)<1$. They bound the minimum required power as
\begin{equation}\label{P_relation}
\bm P^{(t+1)}\le\bm P^\star\le\hat{\bm P}.
\end{equation}
The algorithm stops at the prescribed relative sum-power gap. At the iteration limit, it returns a feasible allocation if one has been found, and otherwise reports unresolved status.

\begin{algorithm}[t]
\caption{Power Allocation Under Fixed PA Activation and User Association}
\label{alg:mw_power}
\begin{algorithmic}[1]
\REQUIRE Channels $\{h_{n,m,u}\}$, $\cD$, $\{\Gamma_u\}$, $\sigma^2$, tolerance $\varepsilon$, iteration limit $t_{\max}$.
\ENSURE Lower bound $\bm P^{(t+1)}$, feasible $(\hat{\bm P},\hat{\bm\alpha})$ if found, and status.
\STATE Compute $\{H_{n,u}\}$; return infeasible if $|H_{n,u}|=0$ for any $u\in\cU_n$.
\STATE Set $\bm P^{(0)}\leftarrow\bm0$; no feasible vector is stored.
\FOR{$t=0,\ldots,t_{\max}-1$}
\STATE $\bm P^{(t+1)}\leftarrow\bm T_\cD(\bm P^{(t)})$.
\STATE Form $\mathbf B,\mathbf b$ using the orders at $\bm P^{(t+1)}$.
\IF{$\rho(\mathbf B)<1$}
\STATE Store $\hat{\bm P}\leftarrow(\mathbf I-\mathbf B)^{-1}\mathbf b$.
\IF{$\|\hat{\bm P}-\bm P^{(t+1)}\|_1\le\varepsilon\|\hat{\bm P}\|_1$}
\STATE \textbf{break}.
\ENDIF
\ENDIF
\ENDFOR
\IF{no feasible vector is stored}
\RETURN $\bm P^{(t+1)}$ with unresolved status.
\ENDIF
\STATE Compute the SIC orders with $\hat{\bm P}$ and the power allocation coefficients $\hat{\bm\alpha}=(\alpha_{n,u})_{n\in\cN_+,u\in\cU}$ in each waveguide by using \eqref{eq:I_nu}, \eqref{ieq:I_and_Order} and \eqref{opt_alpha}.
\RETURN $\bm P^{(t+1)},\hat{\bm P},\hat{\bm\alpha}$ with feasible status.
\end{algorithmic}
\end{algorithm}
\begin{algorithm}[t]
\caption{Joint User Association and PA Activation}
\label{alg:mw_joint}
\begin{algorithmic}[1]
\REQUIRE Channels $\{h_{n,m,u}\}$, $\{\Gamma_u\}$, $\sigma^2$, $\bar U$, and search limits.
\ENSURE Feasible $(\cD,\hat{\bm P},\hat{\bm\alpha})$, or infeasible/unresolved.
\STATE Compute $P_{n,u}^{\min}$ by Algorithm~\ref{alg:sweep} and solve
\eqref{eq:joint_initial_association}; return infeasible if the
assignment problem is infeasible.
\STATE Initialize $\cD^{(0)}$ using Algorithms~\ref{alg:sweep}
and~\ref{alg:gls}.

\STATE Apply Algorithm~\ref{alg:mw_power} with bounded restarts as needed; return unresolved if initialization fails.
\STATE Store the certified feasible configuration as $\cD$, with its allocation and both power bounds.
\REPEAT
    \STATE $\mathrm{changed}\leftarrow\mathrm{false}$.
    \FOR{each $n\in\cN_+$ in a fixed order}
        \STATE Obtain a feasible block candidate $\cD'$ using the
        adapted Algorithm~\ref{alg:bnb} or~\ref{alg:gls}.
        \IF{$\|\hat{\bm P}(\cD')\|_1<\|\bm P^{(t+1)}(\cD)\|_1$}
            \STATE Store $\cD\leftarrow\cD'$ and its allocation and
            bounds.
            \STATE Set $\mathrm{changed}\leftarrow\mathrm{true}$.
        \ENDIF
    \ENDFOR
    \STATE Evaluate admissible transfers \eqref{eq:joint_transfer}
    and exchanges \eqref{eq:joint_exchange} by Algorithm~\ref{alg:mw_power}.
    \IF{a feasible candidate satisfies \eqref{eq:joint_acceptance}}
        \STATE Choose the qualifying $\cD'$ minimizing $\|\hat{\bm P}(\cD')\|_1$.
        \STATE Store $\cD\leftarrow\cD'$ and its allocation and
        bounds.
        \STATE Set $\mathrm{changed}\leftarrow\mathrm{true}$.
    \ENDIF
\UNTIL{$\mathrm{changed}=\mathrm{false}$ or the search budget is exhausted}
\STATE \textbf{return} $\cD$, $\hat{\bm P}$, and $\hat{\bm\alpha}$.
\end{algorithmic}
\end{algorithm}
\subsection{Joint User Association and PA Activation}
\label{sec:joint_activation_association}
We address the joint PA activation and user association through three main steps. First, we construct a feasible initial association and PA configuration. Second, we update each waveguide's active PA set while fixing the association and the other PA sets. Third, we update the association through user transfers and exchanges. Alternating the last two steps allows PA activation and user grouping to adapt to each other.

Algorithm~\ref{alg:mw_joint} implements this procedure using Algorithm~\ref{alg:mw_power} to evaluate candidate configurations and verify power reductions. For the current configuration $\cD$, the lower and feasible upper power vectors in \eqref{P_relation} satisfy
\begin{equation}\label{eq:joint_cost_interval}
\|\bm P^{(t+1)}(\cD)\|_1\le\|\bm P^\star(\cD)\|_1\le\|\hat{\bm P}(\cD)\|_1,
\end{equation}
where $t$ is the last power-evaluation iteration for $\cD$. Each candidate $\cD'$ is evaluated separately and accepted only if it has a feasible allocation satisfying
\begin{equation}\label{eq:joint_acceptance}
\|\hat{\bm P}(\cD')\|_1<\|\bm P^{(t+1)}(\cD)\|_1.
\end{equation}
This test certifies a strict reduction in optimized network power without requiring the power evaluations to converge fully. The updates continue until no candidate passes this test or the search budget is exhausted. The three steps are detailed below.

\emph{Initialization.}
Ignoring inter-waveguide interference, we compute the minimum power needed to serve each user alone on each waveguide based on \eqref{optP_SWSU} as
\begin{equation}
\textstyle
P_{n,u}^{\min}\triangleq
\min_{\emptyset\ne\cA\subseteq\cM_n}
\frac{\sigma^2\Gamma_u|\cA|}
{\left|\sum_{m\in\cA}h_{n,m,u}\right|^2},
\ n\in\cN,\ u\in\cU.
\label{eq:joint_singleton_cost}
\end{equation}
Algorithm~\ref{alg:sweep} computes these costs with the input substitutions
$\{h_m\}=\{h_{n,m,u}\}_{m\in\cM_n}$ and
$\Gamma=\Gamma_u$.
The resulting association problem is a binary linear integer program given by
\begin{equation}
\begin{aligned}
\min_{\bm\phi}\quad
&\sum_{n\in\cN}\sum_{u\in\cU}P_{n,u}^{\min}\phi_{n,u}\\
\mathrm{s.t.}\quad
&\sum_{n\in\cN}\phi_{n,u}=1,\quad u\in\cU,\\
&\sum_{u\in\cU}\phi_{n,u}\le\bar U,\quad n\in\cN,\\
&\phi_{n,u}\in\{0,1\}.
\end{aligned}
\label{eq:joint_initial_association}
\end{equation}
This is a capacity-constrained minimum-cost flow problem, which can be solved by successive shortest path algorithm \cite[Alg.~B]{EdmondsKarp1972}. 
Given the association, initialize each serving waveguide by Algorithm~\ref{alg:sweep} for one user and Algorithm~\ref{alg:gls} otherwise. Unused waveguides remain silent. Algorithm~\ref{alg:mw_power} checks coupled feasibility. Bounded restarts may perturb assignment costs or initial PA sets. Only a certified feasible configuration is accepted, and exhaustion of the initialization budget is reported as unresolved. A supplied feasible start also suffices.

\emph{PA activation update.}
Let $\cD_{n\leftarrow\cA}$ represent the configuration with only $\tilde{\cM}_n$ replaced by
$\cA$. For fixed association and other PA sets, the block problem is
\begin{equation}
\textstyle
\min_{\emptyset\ne\cA\subseteq\cM_n}
\|\bm P^\star(\cD_{n\leftarrow\cA})\|_1.
\label{eq:joint_activation_block}
\end{equation}
To apply Algorithm~\ref{alg:bnb} to solve \eqref{eq:joint_activation_block}, we construct a network-wide lower bound for pruning as
\begin{align}
\textstyle \label{eq:joint_activation_bound}
    P_n^{\mathrm{LB}}(\tilde{\cM}_n,\cM_{\mathrm c,n})
\triangleq P_{\mathrm{iso},n}^{\mathrm{LB}}
(\tilde{\cM}_n,\cM_{\mathrm c,n})+\sum_{\ell\in\cN_+\setminus\{n\}}
P_\ell^{\mathrm{iso}},
\end{align}
where $P_\ell^{\mathrm{iso}}$ is the minimum transmit power of waveguide $\ell$ without considering inter-waveguide interference,
and its expression can be derived by using Lemma 1.
As for $P_{\mathrm{iso},n}^{\mathrm{LB}}
(\tilde{\cM}_n,\cM_{\mathrm c,n})$, it can be obtained from \eqref{eq:bound_combined} in Lemma \ref{lem:bound}, by substituting $\tilde{\cM}=\tilde{\cM}_n$, $\cM_{\mathrm c}=\cM_{\mathrm c,n}$, $\cU=\cU_n$ and $h_{m,u}=h_{n,m,u}$.
For every nonempty superset $\tilde{\cM}_n\cup\cM_{\mathrm c,n}^-$, with $\cM_{\mathrm c,n}^-\subseteq\cM_{\mathrm c,n}$, removing interference gives
\begin{equation}
\|\bm P^\star(\cD_{n\leftarrow\tilde{\cM}_n\cup\cM_{\mathrm c,n}^-})\|_1
\ge P_n^{\mathrm{LB}}(\tilde{\cM}_n,\cM_{\mathrm c,n}).
\label{eq:joint_bound_validity}
\end{equation}
The subscript $n$ identifies the updated block, while $P_n^{\mathrm{LB}}$ bounds total network power. The sum over $\ell\ne n$ is constant within this block search.

Within the block search, replace the single-waveguide evaluator in Algorithm~\ref{alg:bnb} by Algorithm~\ref{alg:mw_power} on the full network. Accept the best feasible candidate only under \eqref{eq:joint_acceptance}. 
In Algorithm~\ref{alg:mw_joint}, Algorithm~\ref{alg:gls} can replace B\&B to reduce the search cost.

\emph{Association update.}
We consider two types of user reassignment between distinct waveguides $n$ and $\ell$. A user $u\in\cU_n$ can be transferred to waveguide $\ell$ if $|\cU_\ell|<\bar U$, giving
\begin{equation}
\cU_n'=\cU_n\setminus\{u\},\qquad
\cU_\ell'=\cU_\ell\cup\{u\}.
\label{eq:joint_transfer}
\end{equation}
Alternatively, users $u\in\cU_n$ and $v\in\cU_\ell$ can be exchanged without changing either waveguide's user count, giving
\begin{equation}
\begin{aligned}
\cU_n'=(\cU_n\setminus\{u\})\cup\{v\},\ \cU_\ell'=(\cU_\ell\setminus\{v\})\cup\{u\}.
\end{aligned}
\label{eq:joint_exchange}
\end{equation}
After each move, an emptied waveguide is switched off. A newly used waveguide is initialized with the single-user optimal PA set from Algorithm~\ref{alg:sweep}. Moves without a valid nonempty set are omitted. All other PA sets are retained.

Algorithm~\ref{alg:mw_power} evaluates the resulting candidate configurations $\cD'$ within the search budget. Among the candidates with a feasible power allocation satisfying \eqref{eq:joint_acceptance}, we accept the one with the smallest $\|\hat{\bm P}(\cD')\|_1$. If none qualifies, the association is retained. PA activation is reoptimized in the next pass after an accepted reassignment.
Both update steps use the same acceptance test, whose power bounds certify improvement before the evaluator converges. Strict descent rules out repeated visits among the finitely many admissible configurations. These properties are established below.
\begin{samepage}
\begin{myprop}[Feasible descent and termination]
\label{prop:mw_descent}
Starting from a feasible configuration, Algorithm~\ref{alg:mw_joint}
preserves feasibility and accepts finitely many updates satisfying \eqref{eq:joint_acceptance}.
\end{myprop}
\begin{proof}
Every accepted candidate carries a feasible power allocation and
satisfies
\begin{equation}
 \|\bm P^\star(\cD')\|_1 {\le} \|\hat{\bm P}(\cD')\|_1{<}\|\bm P^{(t+1)}(\cD)\|_1{\le} \|\bm P^\star(\cD)\|_1.
\label{eq:joint_certified_descent}
\end{equation}
Thus, no configuration is revisited. There are finitely many admissible association and activation configurations, proving finite accepted descent. Moreover, \eqref{eq:joint_cost_interval}
shows that the stored feasible sum power also decreases at each accepted update.
\end{proof}
\end{samepage}

Algorithm~\ref{alg:mw_joint} returns $\cD=(\bm\phi,\bm\xi)$ and the feasible power allocation $(\hat{\bm P},\hat{\bm\alpha})$ computed by Algorithm~\ref{alg:mw_power}. 
These outputs specify all variables and form a feasible solution to $\cP_1$. For a fixed feasible $\cD$, the power iteration in Theorem~\ref{thm:uncapped_power} converges to the globally optimal power vector, while its finite-iteration output is accompanied by the bounds in \eqref{P_relation}. Proposition~\ref{prop:mw_descent} guarantees feasible power reduction at every accepted activation or association update.

The computational cost depends on the candidates examined in the two update steps.
Each association pass has at most $U(N-1)$ transfers and $U(U-1)/2$ exchanges. For PA activation, B\&B has exponential worst-case complexity in $M$, whereas each GLS neighborhood scan examines $O(M^2)$ candidates per serving waveguide. Both steps use Algorithm~\ref{alg:mw_power} to evaluate each candidate under inter-waveguide interference.
\section{Simulation Results}\label{sec:simulations}
This section validates the theoretical analysis and evaluates the power savings of the proposed algorithms. 
\subsection{Simulation Settings and Comparison Benchmarks}\label{sec:sim_setting}
Users are independently and uniformly distributed in $[0,10]\times[0,10]~\mathrm m^2$. The parallel waveguides have height $d$ and coordinates $x_{n,m}=10(n-1)/(N-1)$ for $N\ge2$, with equal spacing $D=10/(N-1)$ m. For $N=1$, the waveguide is at $x=5$. Feeds are at $y_{n,0}=0$, and candidate PAs are at $y_{n,m}=Lm/M$ for all $n\in\cN$. Channels follow the deterministic LoS model \eqref{channel_gain}. Only user positions are random. Unless specified otherwise, each point uses $500$ location realizations. We require $U\le N\bar U$ to maintain feasibility. Other parameters are given in Table~\ref{tab:sim_settings}.

\begin{table}[t]
\centering
\caption{Simulation Parameters}
\label{tab:sim_settings}
\small\setlength{\tabcolsep}{4pt}
\begin{tabular}{ll}
\toprule
Parameter & Value \\
\midrule
Carrier frequency $f_{\mathrm c}$ & $28~\mathrm{GHz}$ \\
Service region & $10~\mathrm m\times10~\mathrm m$ \\
Length of waveguides $L$ & $10~\mathrm m$\\
Height of waveguides $d$ & $3~\mathrm m$ \\
Effective refractive index $n_{\mathrm{eff}}$ & $1.4$ \\
Noise power $\sigma^2$ & $-90~\mathrm{dBm}$ ($10^{-12}~\mathrm W$) \\
Bandwidth $W$ & $1~\mathrm{Hz}$ \\

\bottomrule
\end{tabular}
\end{table}

The comparison benchmarks are defined below.
\begin{itemize}
\item \emph{CG+POAA} \cite{Wang2025Activation}. CG selects activation and association with equal user powers. Finite-iteration POAA then optimizes power allocation for sum rate maximization. Each occupied waveguide transmits at $10$ mW, subject to a per-user minimum rate $R_{\min}$. Unused waveguides are silent.
\item \emph{Full activation (FA)}. Activate all candidates.
\item \emph{Closest-PA activation (CPA)}. Activate the union of the strongest individual PAs for the served users.
\item \emph{Random-$K$ activation (RA)}. Uniformly select $K=M/2$ PAs for the even values of $M$ tested here.
\item \emph{Top-$K$ activation (TKA)}. With the same $K=M/2$, select the candidates with the largest $\sum_{u\in\cU_n}|h_{n,m,u}|^2$.
\item \emph{Isolated-power-based association (IPBA)}. Use the initialization in \eqref{eq:joint_initial_association} and retain its assignment.
\item \emph{Minimum-distance association (MDA)}. Replace the cost in \eqref{eq:joint_initial_association} by $d_{n,u}=|\tilde x_u-x_{n,0}|$, with unchanged capacities.
\end{itemize}
It should be noted that for comparisons with CG+POAA, which was originally designed for sum rate maximization, its attained individual rates become the targets $\{R_u^{\mathrm c}\}$ of every competing scheme. Only locations where the reference meets $R_{\min}$ are retained, and all curves at each point use this common set. 
\subsection{Single-Waveguide, Single-User Results}\label{sec:single_user_results}
We set $R^{\mathrm c}=0.5$ bit/s. For $M\in\{4,8,12,16\}$ and $500$ locations per case, Algorithm~\ref{alg:sweep} and exhaustive search attain the same power, consistent with Proposition~\ref{prop:sweep}. Table~\ref{tab:single_evaluations} compares objective evaluations. Although the proposed method evaluates more sets for the two smallest cases, exhaustive search requires $4.4$ and over $30$ times as many evaluations at $M=12$ and $16$, respectively.
\setcounter{figure}{4}
\begin{figure*}[!t]
\centering
\includegraphics[width=0.84\textwidth]{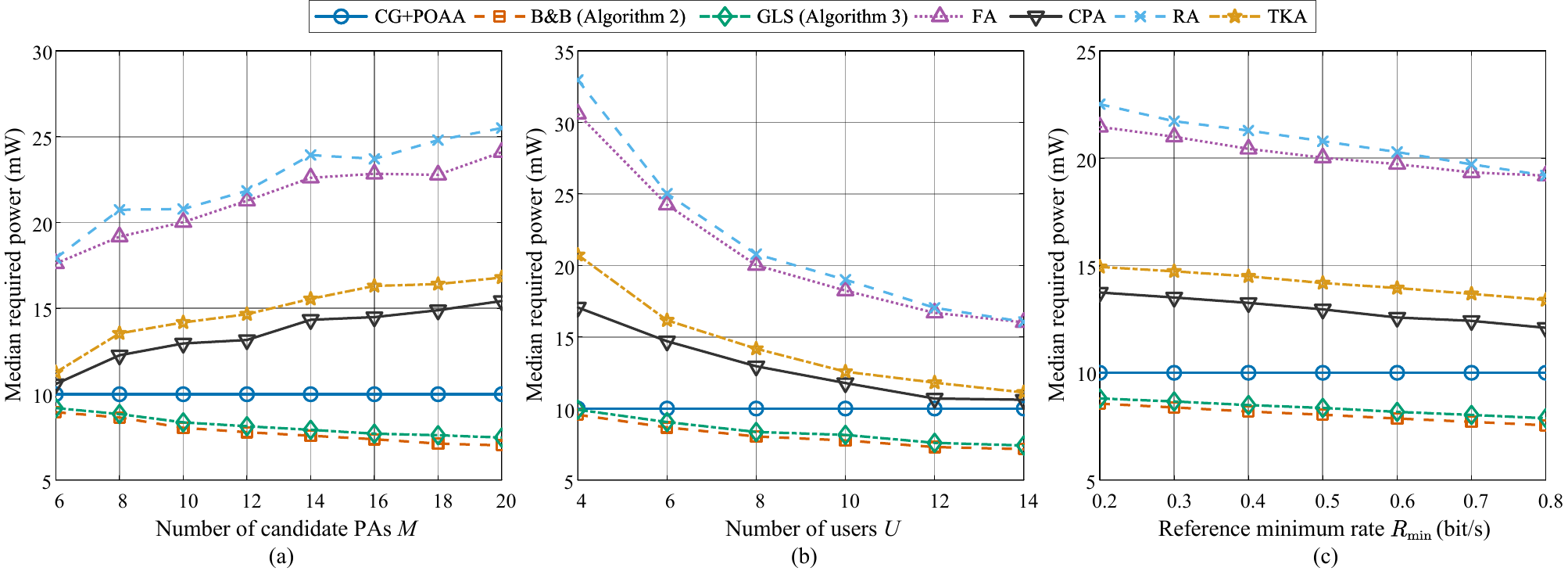}
\caption{Median required transmit power versus different parameters. (a) Candidate count, $U=8$, $R_{\min}=0.5$ bit/s. (b) User count, $M=10$, $R_{\min}=0.5$ bit/s. (c) Reference minimum rate, $(M,U)=(10,8)$.}
\label{fig:cg_poaa_median}
\end{figure*}
\setcounter{figure}{2}
\begin{figure}[!t]
\centering
\includegraphics[width=0.34\textwidth]{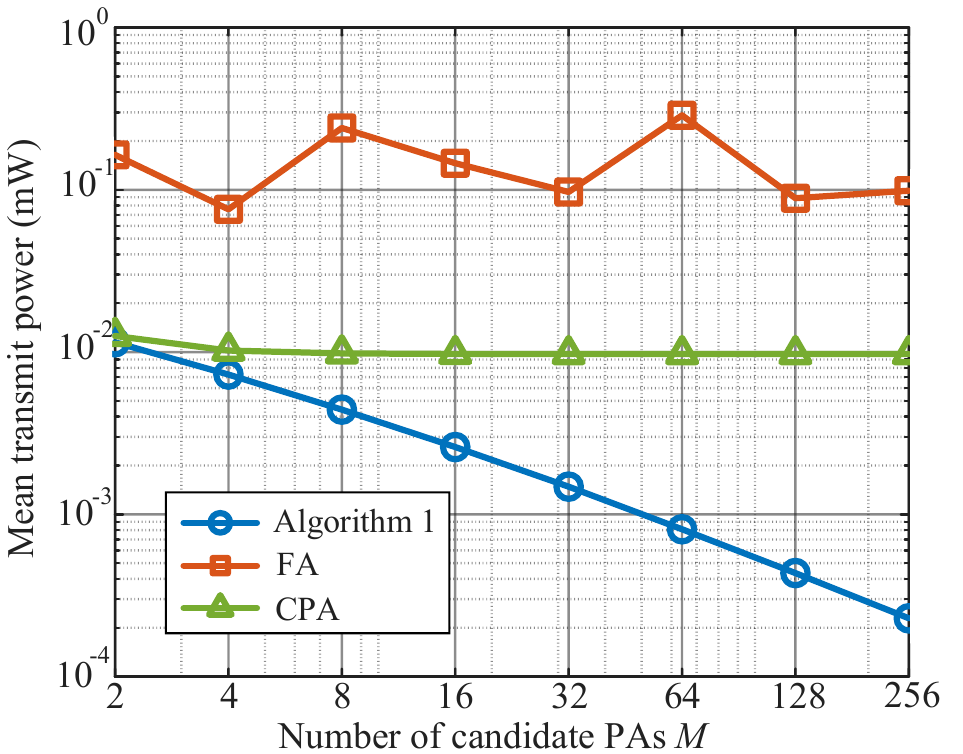}
\caption{Mean required transmit power versus $M$.}
\label{fig:sw_su_power}
\end{figure}
\begin{figure}[!t]
\centering
\includegraphics[width=0.34\textwidth]{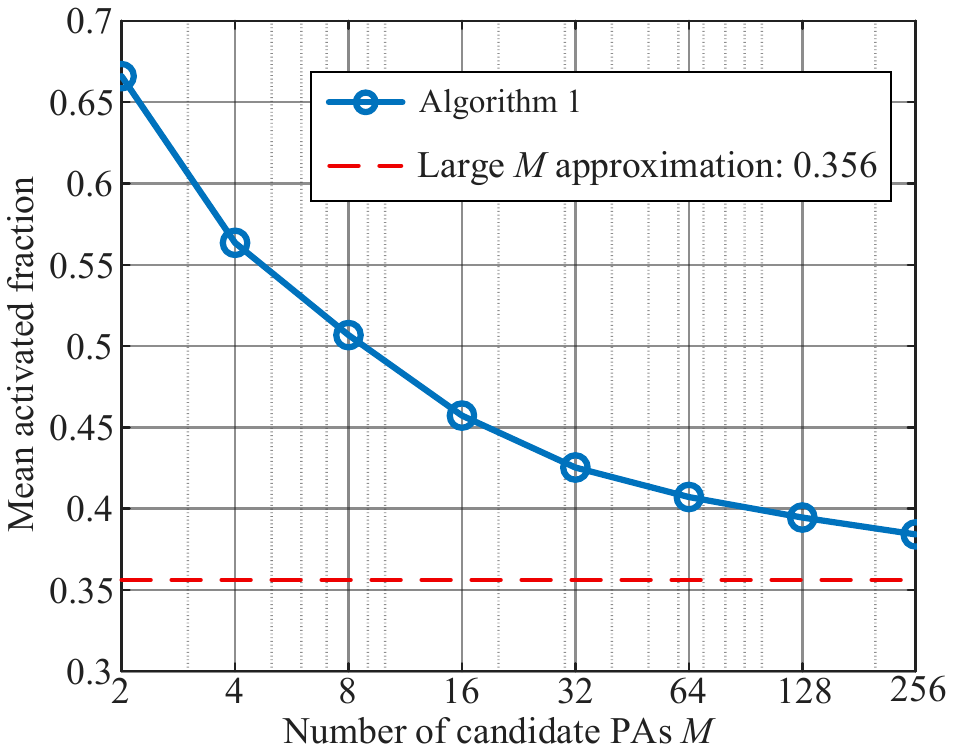}
\caption{Mean activated fraction versus $M$.}
\label{fig:single_fraction}
\end{figure}
\begin{table}[t]
\centering\small
\caption{Numbers of executed objective evaluations}
\label{tab:single_evaluations}
\setlength{\tabcolsep}{4pt}
\begin{tabular}{rccc}
\toprule
$M$ & Algorithm~\ref{alg:sweep} & Exhaustive & Exhaustive/Alg.~\ref{alg:sweep}\\
\midrule
4 & 40 & 15 & 0.375 \\
8 & 288 & 255 & 0.885 \\
12 & 936 & 4,095 & 4.375 \\
16 & 2,176 & 65,535 & 30.117 \\
\bottomrule
\end{tabular}
\end{table}

Fig.~\ref{fig:sw_su_power} compares the mean transmit power required by Algorithm~\ref{alg:sweep}, FA, and CPA to meet the same target rate $R^{\mathrm c}=0.5$ bit/s. As $M$ increases, the proposed algorithm requires progressively less power, whereas CPA levels off and FA exhibits substantial fluctuations. The proposed method therefore achieves increasing power savings with a larger $M$. These gains come from selecting PAs whose channel contributions combine favorably. A denser candidate grid provides more opportunities for such selection. In contrast, CPA activates only the closest PA. With $M$ increasing, the distance between user and the activated PA approaches the geometric minimum, so its channel gain saturates.
FA exhibits pronounced fluctuations because contributions with different phases can nearly cancel in some unfavorable locations, no matter how large $M$ is.

In Fig.~\ref{fig:single_fraction}, the mean activated fraction decreases from $0.6895$ at $M=2$ to $0.3837$ at $M=256$. To interpret this trend, write the dense-waveguide channel as $h(y)=A(y)e^{j\arg h(y)}$, with
\begin{equation}
A(y)=\frac{\sqrt\eta}{\sqrt{(\tilde x_1-x_{1,0})^2+(\tilde y_1-y)^2+d^2}}.
\end{equation}
At $28$ GHz, phase varies rapidly relative to amplitude. We approximate it as locally uniform while retaining the spatial amplitude variation. For threshold $\tau>0$, let $\kappa_\tau(y)=\arccos(\min\{\tau/A(y),1\})$. The activated fraction and in-phase contribution per candidate are
\begin{align}
q(\tau)&=\frac{1}{\pi L}\int_0^L\kappa_\tau(y)\,dy,\\
g(\tau)&=\frac{1}{\pi L}\int_0^L A(y)\sin\kappa_\tau(y)\,dy.
\end{align}
For large $M$, $|H|^2/M\approx g^2(\tau)/q(\tau)$. Using $g'(\tau)=\tau q'(\tau)$, its stationary condition is $g(\tau)=2\tau q(\tau)$. Numerical solution followed by averaging over uniform user locations gives $q^\star\approx0.3561$, close to the simulated $0.3837$ at $M=256$. The gap may reflect finite-grid and phase-averaging effects. 
While $\frac{\mathbb{E}[|\tilde{M}^\star|]}{M}$ decreases with $M$, the average active count $\mathbb{E}[|\tilde{M}^\star|]$ still grows. Denser deployment permits more coherent PAs while rejecting a larger fraction of unfavorable candidates.
\subsection{Single-Waveguide, Multi-User Results}\label{sec:single_waveguide_multi_user}
Noticing the FA fluctuation in Fig.~\ref{fig:sw_su_power}, we use the median in Fig.~\ref{fig:cg_poaa_median} to describe typical power variation trends. 
Following Section~\ref{sec:sim_setting}, all schemes reproduce the individual rates attained by CG+POAA. All other schemes use the same optimal power allocation in Lemma~\ref{Lemma:opt_P_SW} for a fair comparison.

We can see from Fig.~\ref{fig:cg_poaa_median} that B\&B and GLS consumes less powers than all the benchmarks. In Fig.~\ref{fig:cg_poaa_median}(a), increasing $M$ from $6$ to $20$ reduces the B\&B median power from $8.95$ to $7.02$ mW, increasing its power saving from $10.5\%$ to $29.8\%$ compared with CG+POAA. Savings reach $28.3\%$ at $U=14$ and $24.5\%$ at $R_{\min}=0.8$ bit/s. GLS closely tracks B\&B, with medians at most $6.5\%$ higher over the plotted points.
The trends in Fig.~\ref{fig:cg_poaa_median} reflect both activation and changing reference targets. B\&B and GLS exploit the combined channels, whereas FA/RA ignore phase and CPA/TKA favor individual magnitudes. 
In Fig.~\ref{fig:cg_poaa_median}(a), increasing $M$ provides more opportunities for effective PA selection, widening the power advantage of our methods.
Interestingly, the required powers generally decrease with $U$ and $R_{\min}$ in Figs.~\ref{fig:cg_poaa_median}(b) and (c), while CG+POAA maintains its fixed transmit power. This trend partly reflects the lower reference sum rates attained by CG+POAA. The individual reference rates also change, affecting the required power through Lemma~\ref{Lemma:opt_P_SW}. These curves therefore compare different user-rate targets and do not imply that increasing fixed users' rate requirements reduces power.
\setcounter{figure}{5}
\begin{figure}[!t]
\centering
\includegraphics[width=0.80\linewidth]{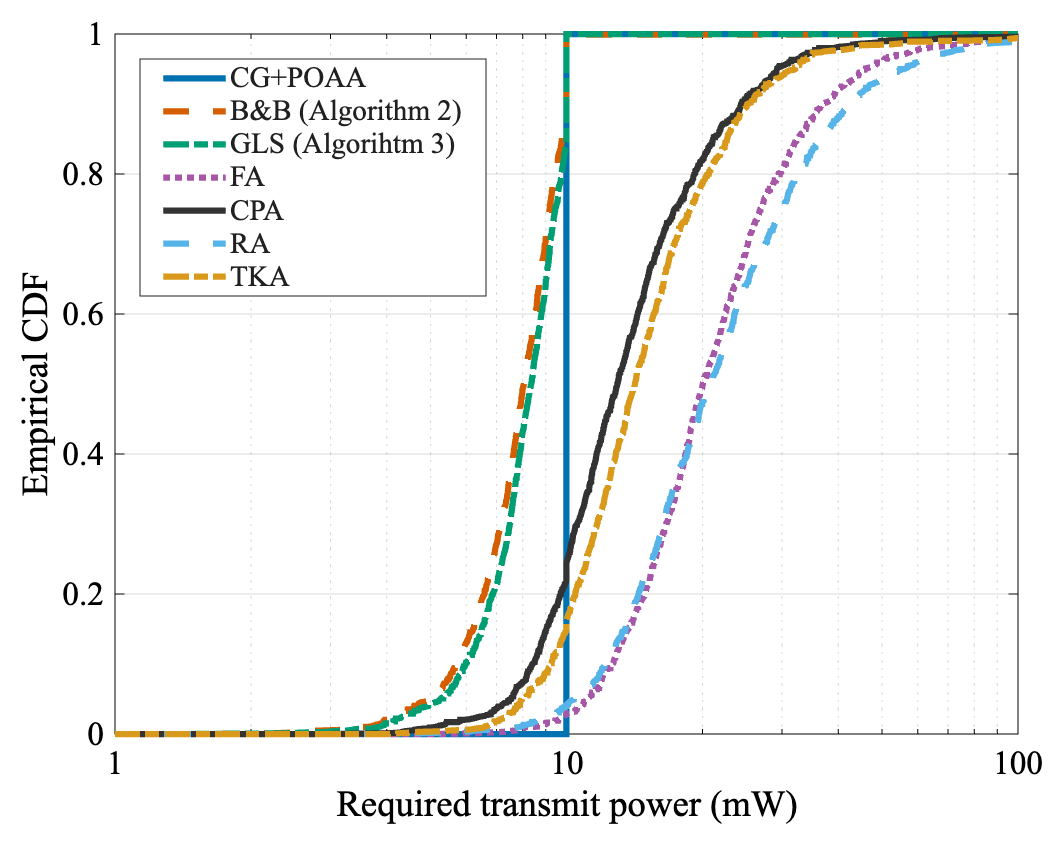}
\caption{CDFs of different PA activation schemes' required transmit power. $(M,U)=(10,8)$ and $R_{\min}=0.5$ bit/s.}
\label{fig:sw_mu_cdf}
\end{figure}

Fig.~\ref{fig:sw_mu_cdf} complements the median comparison by showing the distribution of required transmit power. B\&B and GLS stay within $10$ mW at every retained location. Only $2.8\%$, $24.6\%$, $4.1\%$, and $16.1\%$ of FA, CPA, RA, and TKA outputs meet this budget. B\&B and GLS save at least $10\%$ relative to CG+POAA in $71.1\%$ and $64.7\%$ of locations. Thus, their advantage extends beyond the median and persists against activation benchmarks already using optimal power allocation.

Table~\ref{tab:bnb_runtime} compares three B\&B variants at $U=8$ and $R_{\min}=0.5$ bit/s. 
Raw performs the full include/exclude search. LB-only adds Lemma~\ref{lem:bound}. Both start without a feasible solution and follow the same branch order. GLS+LB uses GLS initialization, whose operation time is included. At $M=18$, LB-only and GLS+LB achieve $2.31$- and $2.66$-fold speedups over Raw, demonstrating the advantage of our lower bounds and initialization method.

\begin{table}[t]
\centering\small
\caption{Mean running times of B\&B variants}
\label{tab:bnb_runtime}
\setlength{\tabcolsep}{3.5pt}
\begin{tabular}{rcccc}
\toprule
$M$ & Raw (s) & LB-only (s) & GLS+LB (s) & Raw/(GLS+LB) \\
\midrule
10 & 0.0879 & 0.0689 & 0.0639 & 1.37 \\
12 & 0.3316 & 0.2258 & 0.2108 & 1.57 \\
14 & 1.3331 & 0.7789 & 0.6876 & 1.94 \\
16 & 5.9190 & 3.5477 & 3.1261 & 1.89 \\
18 & 23.1087 & 10.0064 & 8.6727 & 2.66 \\
\bottomrule
\end{tabular}
\end{table}

\subsection{Multi-Waveguide, Multi-User Results}\label{sec:multi_waveguide_results}
Fig.~\ref{fig:mw_candidates_median} compares CG+POAA with Algorithms~\ref{alg:bnb}+\ref{alg:mw_power}+\ref{alg:mw_joint} and Algorithms~\ref{alg:gls}+\ref{alg:mw_power}+\ref{alg:mw_joint} for $N=5$ waveguides. Over different values of $M$, the median of CG+POAA remains $30$ mW, while the B\&B- and GLS-based medians are $3.61$--$4.90$ and $4.84$--$6.39$ mW, respectively, giving savings of $83.7\%$--$88.0\%$ and $78.7\%$--$83.9\%$. At $M=10$, B\&B outperforms GLS by $38.7\%$.
Unlike Fig.~\ref{fig:cg_poaa_median}(a), the required power in Fig.~\ref{fig:mw_candidates_median} does not decrease with $M$. With multiple waveguides, a PA selection that strengthens the signal to its own users may also increase interference to users served by other waveguides. Activation must therefore balance signal enhancement and interference suppression. In both simulations, CG+POAA is rerun for each $M$, and its achieved individual rates become the constraints of the proposed schemes. The power curves thus reflect both the activation design and changing rate requirements. With the additional interference coupling, the decreasing trend observed for single-waveguide case is not guaranteed in the multi-waveguide scenario.
\begin{figure}[!t]
\centering
\includegraphics[width=0.75\linewidth]{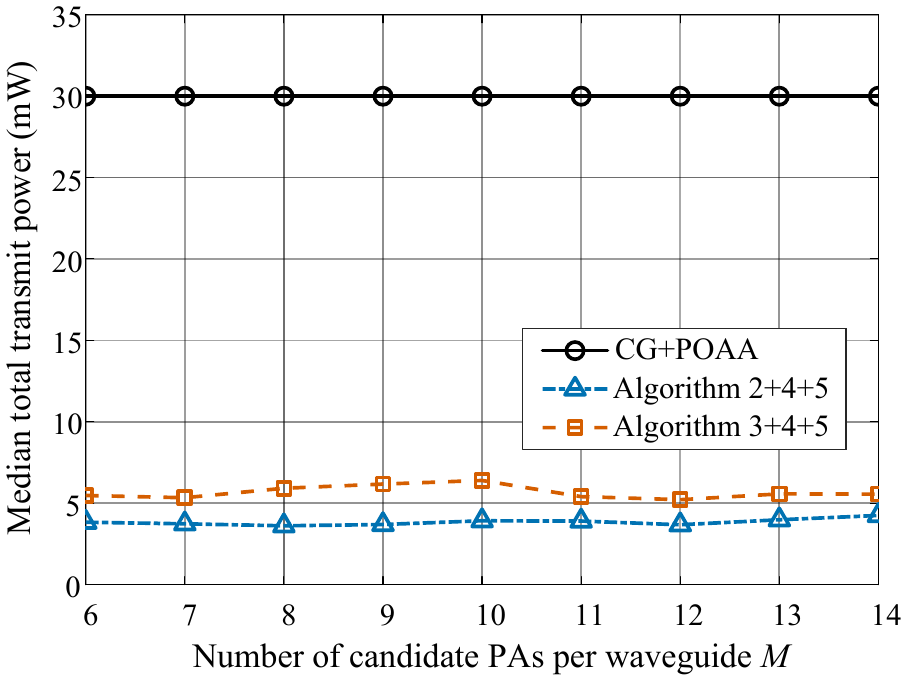}
\caption{Median total transmit power versus $M$. $(N,U,\bar U)=(5,8,4)$ and $R_{\min}=0.1$ bit/s.}
\label{fig:mw_candidates_median}
\end{figure}
\begin{figure}[!t]
\centering
\includegraphics[width=0.75\linewidth]{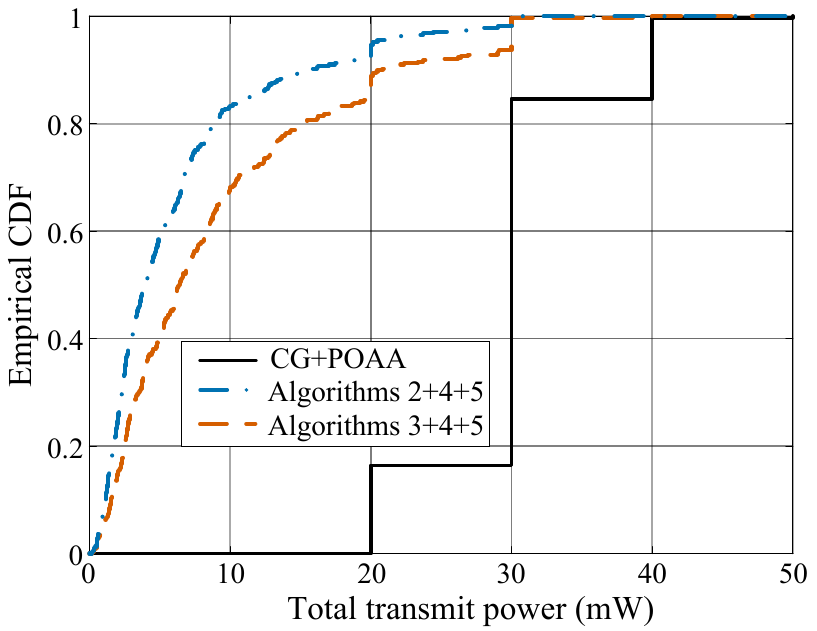}
\caption{CDFs of total transmit power. $(N,M,U,\bar U)=(5,10,8,4)$ and $R_{\min}=0.1$ bit/s.}
\label{fig:mw_joint_power_cdf}
\end{figure}

Fig.~\ref{fig:mw_joint_power_cdf} shows that the power savings extend across user locations. GLS- and B\&B-based joint schemes require at most $10$ mW in $67.7\%$ and $83.3\%$ of locations. CG+POAA requires $20$--$50$ mW. Its step-shaped CDF follows from $10$ mW per occupied waveguide. GLS and B\&B save at least $50\%$ power in $78.6\%$ and $88.1\%$ of locations, supporting the gains across the distribution.

\endgroup

\begin{figure}[!t]
\centering
\includegraphics[width=0.71\linewidth]{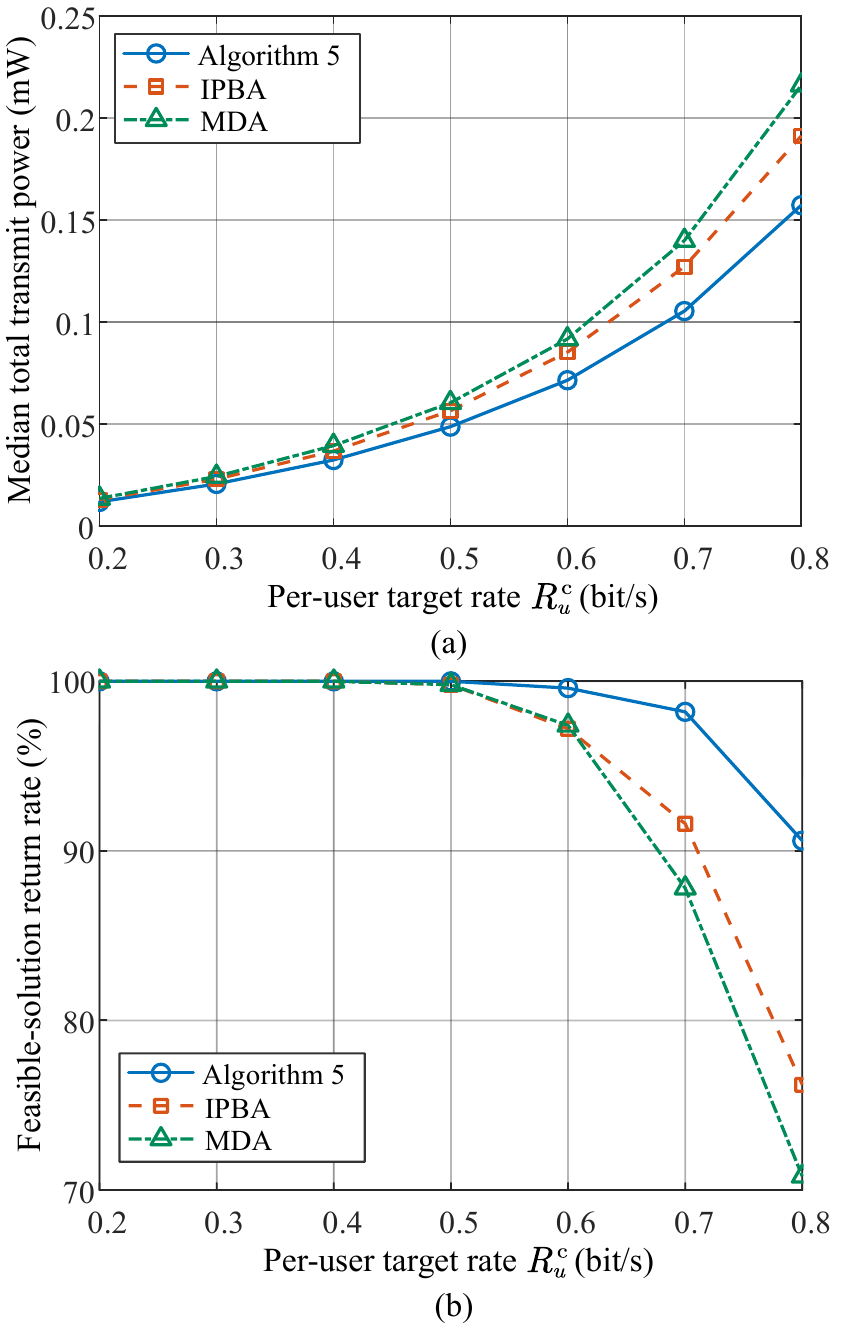}
\caption{Association comparison under uniform per-user target rates. (a) Median total transmit power. (b) Feasible-solution return rate. $(N,M,U,\bar U)=(5,10,8,4)$.}
\label{fig:mw_uniform_qos}
\end{figure}
The preceding comparisons reproduce the rates attained by CG+POAA. We next consider independently prescribed uniform rates to examine how association alone affects the required power and the ability to serve users.
In Fig.~\ref{fig:mw_uniform_qos}(a), power increases with the target rate, and Algorithm~\ref{alg:mw_joint} has the lowest transmit power. At $R_u^{\mathrm{c}}=0.8$ bit/s, it requires $0.157$ mW versus $0.191$ and $0.216$ mW for IPBA and MDA, saving $17.8\%$ and $27.2\%$, respectively. IPBA neglects NOMA loading and inter-waveguide interference. MDA also ignores phase-dependent combining. In contrast, Algorithm~\ref{alg:mw_joint} evaluates reassignment through coupled network power and re-optimizes activation.

Fig.~\ref{fig:mw_uniform_qos}(b) shows that all schemes return feasible solutions at every location up to $R_u^{\mathrm{c}}=0.3$ bit/s. At $R_u^{\mathrm{c}}=0.8$ bit/s, however, the return fractions are $90.6\%$ for Algorithm~\ref{alg:mw_joint}, versus $76.2\%$ and $70.8\%$ for IPBA and MDA, respectively. 
The results illustrate the advantage of our method in terms of providing feasible service at more scenarios. 
\section{Conclusion}
\label{sec:conclusion}
This paper addressed QoS-constrained transmit power minimization in NOMA-assisted PASS with multiple waveguides by jointly optimizing PA activation, user association, and power allocation. The single-waveguide analysis established a projection-threshold structure that permits globally optimal single-user PA activation in polynomial time. For multi-user case, a closed-form globally optimal power allocation scheme was derived, and two analytical lower bounds were developed to accelerate B\&B search through pruning. GLS provided an efficient alternative. Building on these results, we developed multi-waveguide power control that can converge to the global optimum. Integrating this method with PA activation updates and user transfers and exchanges yielded a joint algorithm that effectively reduces total transmit power.
The results highlight the importance of coherent combining in activation design. 
In the reported comparisons, the B\&B-based joint scheme reduced total power by $83.7\%$--$88.0\%$ compared to CG+POAA. For multi-waveguide scenarios, our method not only reduced transmit power but also returned more feasible solutions than the benchmarks.
\appendices
\section{Proof of Theorem~\ref{thm:threshold}}\label{app:threshold}
\begin{proof}
A nonzero channel gives a positive optimum, and no optimal set contains a zero channel, since removing it would increase the gain. For $m\notin \tilde{\cM}^\star$, adding $m$ cannot improve the objective. Lemma~\ref{le:structure} therefore gives
\begin{equation}\label{eq:violate}
|h_m|^2+2\sqrt{|\tilde{\cM}^\star|}\mathrm{Re}\{(H(\tilde{\cM}^\star))^*h_m\}\le |H(\tilde{\cM}^\star)|^2.
\end{equation}
If $h_m\ne0$, this implies
\begin{equation}
\textstyle \label{eq:excluded_projection}
a_m(\theta^\star)\le
\frac{|H(\tilde{\cM}^\star)|}{2\sqrt{|\tilde{\cM}^\star|}}-\frac{|h_m|^2}{2|H(\tilde{\cM}^\star)|\sqrt{|\tilde{\cM}^\star|}}
<\frac{|H(\tilde{\cM}^\star)|}{2\sqrt{|\tilde{\cM}^\star|}}.
\end{equation}
Zero channels also satisfy the strict bound.

For $m\in \tilde{\cM}^\star$ and $|\tilde{\cM}^\star|>1$, removing $m$ cannot improve $|H(\tilde{\cM}^\star)|$, so
\begin{equation}
\textstyle \label{eq:obay}
\frac{\left|\sqrt{|\tilde{\cM}^\star|}H(\tilde{\cM}^\star)-h_m\right|^2}{|\tilde{\cM}^\star|-1}
\le|H(\tilde{\cM}^\star)|^2.
\end{equation}
Expanding the squared magnitude and rearranging yields
\begin{equation}
\textstyle \label{eq:included_projection}
a_m(\theta^\star)\ge
\frac{|H(\tilde{\cM}^\star)|}{2\sqrt{|\tilde{\cM}^\star|}}+\frac{|h_m|^2}{2|H(\tilde{\cM}^\star)|\sqrt{|\tilde{\cM}^\star|}}
>\frac{|H(\tilde{\cM}^\star)|}{2\sqrt{|\tilde{\cM}^\star|}},
\end{equation}
where the strict inequality uses $h_m\ne0$ for every selected PA. If $|\tilde{\cM}^\star|=1$, the selected PA instead satisfies $a_m(\theta^\star)=|h_m|>|h_m|/2$. Together, these inequalities establish \eqref{eq:threshold}.
\end{proof}
\section{Proof of Proposition~\ref{prop:sweep}}\label{app:sweep}
\begin{proof}
Each nonzero channel has two zero-projection angles, and each unequal pair has two equal-projection angles. Hence there are at most $2M+2\binom M2=M^2+M$ events. 
The positive-projection set and its ordering are therefore constant within each event interval.

Every candidate prefix is a feasible nonempty activation set. Thus, $\mathcal S(\theta)\subseteq 2^{\cM}\setminus\{\emptyset\}$ for every $\theta$, giving
\begin{align}\label{Pro4_cond1}
\textstyle
\min_{\emptyset\ne\tilde{\cM}\subseteq\cM}P^\star(\tilde{\cM})
\le\min_{\theta\in[0,2\pi)}\ \min_{\tilde{\cM}\in\mathcal S(\theta)}P^\star(\tilde{\cM}).
\end{align}
Conversely, let $\tilde{\cM}^\star$ be a global optimum and $\theta^\star=\arg H(\tilde{\cM}^\star)\bmod 2\pi$. By Theorem~\ref{thm:threshold}, its members have strictly positive projections at $\theta^\star$, each larger than every nonmember's projection. Therefore, $\tilde{\cM}^\star\in\mathcal S(\theta^\star)$, and
\begin{align}\label{Pro4_cond2}
\textstyle
\min_{\theta\in[0,2\pi)}\ \min_{\tilde{\cM}\in\mathcal S(\theta)}P^\star(\tilde{\cM})
\le P^\star(\tilde{\cM}^\star).
\end{align}
Combining \eqref{Pro4_cond1} and \eqref{Pro4_cond2} yields \eqref{eq:sweep_opt}.
\end{proof}
\section{Proof of Lemma~\ref{lem:bound}}\label{app:bnb_bound}
\begin{proof}
The triangle inequality gives the superset bound
\begin{equation}
\textstyle \label{eq:channel_bound}
|H_u(\tilde{\cM}^+)|^2=\frac{|\sum_{m\in \tilde{\cM}^+}h_{m,u}|^2}{|\tilde{\cM}|+k}
\le\frac{D_u(k)}{|\tilde{\cM}|+k}.
\end{equation}
Applying Lemma~\ref{Lemma:opt_P_SW} to this superset gives
\begin{equation}
\textstyle \label{eq:bound_evaluator}
P^\star(\tilde{\cM}^+)=\sigma^2\sum_{u=1}^{U}
\frac{\Gamma_{\tilde\pi(u)}\prod_{i<u}(1+\Gamma_{\tilde\pi(i)})}
{|H_{\tilde\pi(u)}(\tilde{\cM}^+)|^2}.
\end{equation}
Replacing each denominator by $\max_u \frac{D_u(k)}{(|\tilde{\cM}|+k)}$ and using the telescoping identity
\begin{align}
\textstyle \label{eq:sic_telescope}
\sum_{u=1}^{U}\Gamma_{\tilde\pi(u)}\prod_{i<u}(1+\Gamma_{\tilde\pi(i)})
=\prod_{u\in\cU}(1+\Gamma_u)-1
\end{align}
prove \eqref{eq:bound}.
Alternatively, each SIC product $\prod_{i<u}(1+\Gamma_{\tilde\pi(i)})$ in \eqref{eq:bound_evaluator} is at least one. Dropping these products and applying \eqref{eq:channel_bound} user by user yields \eqref{eq:bound_separable}. Thus both bounds hold for a fixed admissible cardinality $k$, as does their maximum. Taking the minimum over every admissible superset $\tilde{\cM}^+$ yields \eqref{eq:bound_combined}.
\end{proof}
\section{Proof of Theorem~\ref{thm:uncapped_power}}\label{app:power}
\begin{proof}
If $\bm P$ is feasible, choose the minimizing order on each waveguide at $\bm P$. The corresponding $\mathbf B\ge0$ and $\mathbf b>0$ satisfy $\bm P\ge\mathbf B\bm P+\mathbf b>\mathbf B\bm P$, hence $\bm P>\bm0$. With $\mathbf S=\operatorname{diag}(\bm P)$,
\begin{equation}
\textstyle \rho(\mathbf B)\le\|\mathbf S^{-1}\mathbf B\mathbf S\|_\infty
=\max_{n\in\cN_+}\frac{(\mathbf B\bm P)_n}{P_n}<1.
\end{equation}
Conversely, if an order tuple gives $\rho(\mathbf B)<1$, then
\begin{equation}\label{eq:uncapped_affine_solution}
\textstyle \bm P=(\mathbf I-\mathbf B)^{-1}\mathbf b
=\sum_{k=0}^{\infty}\mathbf B^k\mathbf b>\bm0.
\end{equation}
Since $\bm T_\cD(\bm P)\le\mathbf B\bm P+\mathbf b=\bm P$, this vector is feasible.

Each fixed-order affine map is a standard interference function. Their componentwise minimum $\bm T_\cD$ is also standard \cite[Th.~5]{yate}. Feasibility therefore implies a unique fixed point and convergence of the power iteration \cite[Th.~2]{yate}. Starting from zero, monotonicity gives $\bm0\le\bm P^{(t)}\le\bm P^{(t+1)}\le\hat{\bm P}$ for every feasible $\hat{\bm P}$. Taking limits shows that the fixed point is componentwise least and uniquely minimizes total power.
\end{proof}
\bibliographystyle{IEEEtran}
\bibliography{reference}
 \end{document}